\PassOptionsToPackage{hyperfootnotes=false}{hyperref}
\documentclass[fleqn,usenatbib]{mnras}

\usepackage{newtxtext,newtxmath}
\usepackage[T1]{fontenc}
\DeclareRobustCommand{\VAN}[3]{#2}
\let\VANthebibliography\thebibliography
\def\thebibliography{\DeclareRobustCommand{\VAN}[3]{##3}\VANthebibliography}

\usepackage{graphicx}
\usepackage{amsmath}
\usepackage{booktabs}
\usepackage[flushleft]{threeparttable}
\usepackage{subcaption}
\usepackage{multirow}
\usepackage{dblfloatfix}
\usepackage{pdflscape}
\usepackage{siunitx}
\usepackage{tabularx}
\usepackage[dvipsnames]{xcolor}
\usepackage[final]{microtype}
\usepackage{orcidlink}
\usepackage{bm}

\setcitestyle{comma}

\title[Spinning dust emission in M16 and M17]{COMAP Galactic science II: Observations of spinning-dust emission at 30\,GHz in the Eagle and Omega nebulae}

\author[G. A. Hoerning et al.]{Gabriel A. Hoerning$^{\mathrm{\orcidlink{0000-0002-8677-6656}}}$\!,$^{1}$\thanks{E-mail: gabriel.amanciohoerning@manchester.ac.uk}
Clive Dickinson$^\mathrm{\orcidlink{0000-0002-0045-442X}}$\!,$^{1}$
Joseph Gallagher$^\mathrm{\orcidlink{0009-0001-4138-4552}}$\!,$^{1}$
Stuart E. Harper$^\mathrm{\orcidlink{0000-0001-7911-5553}}$\!,$^{1}$
\newauthor 
Roke Cepeda-Arroita$^\mathrm{\orcidlink{0000-0002-9043-2645}}$\!,$^{2,3}$
Kieran A.~Cleary$^\mathrm{\orcidlink{0000-0002-8214-8265}}$\!,$^{4}$
Brandon S.~Hensley$^\mathrm{\orcidlink{0000-0001-7449-4638}}$\!,$^{5}$
Roberta Paladini$^\mathrm{\orcidlink{0000-0003-0948-6716}}$\!,$^{6}$
\newauthor
Timothy J. Pearson$^\mathrm{\orcidlink{0000-0001-5213-6231}}$\!,$^{7}$
Thomas J. Rennie$^\mathrm{\orcidlink{0000-0002-1667-3897}}$\!,$^{8}$
Patrick C. Breysse$^\mathrm{\orcidlink{0000-0001-8382-5275}}$\!,$^{9}$
Joshua O. Gundersen$^\mathrm{\orcidlink{0000-0002-7524-4355}}$\!,$^{10}$
\newauthor
Jonas G. S. Lunde$^\mathrm{\orcidlink{0000-0002-7091-8779}}$\,$^{11}$
and Samuel R. Mason$^\mathrm{\orcidlink{0009-0001-1267-952X}}$\,$^{10}$\\
\\
$^{1}$Jodrell Bank Centre for Astrophysics, Department of Physics \& Astronomy, The University of Manchester, Oxford Road, Manchester, M13 9PL, UK\\
$^{2}$Instituto de Astrof\'{i}sica de Canarias, 38200 La Laguna, Tenerife, Canary Islands, Spain\\
$^{3}$Departamento de Astrof\'{i}sica, Universidad de La Laguna (ULL), 38206 La Laguna, Tenerife, Spain\\
$^{4}$California Institute of Technology, 1200 E. California Blvd., Pasadena, CA 91125, USA \\
$^{5}$Jet Propulsion Laboratory, California Institute of Technology, 4800 Oak Grove Drive, Pasadena, CA 91109, USA \\
$^{6}$Infrared Processing Analysis Center, California Institute of Technology, Pasadena, CA 91125, USA \\ 
$^{7}$Cahill Centre for Astronomy and Astrophysics, California Institute of Technology, Pasadena, CA 91125, USA\\ 
$^{8}$Department of Physics and Astronomy, University of British Columbia, Vancouver, BC Canada V6T 1Z1, Canada\\
$^{9}$Department of Physics, Southern Methodist University, Dallas, TX 75275, USA\\
$^{10}$Department of Physics, University of Miami, 1320 Campo Sano Avenue, Coral Gables, FL 33146, USA\\
$^{11}$Institute of Theoretical Astrophysics, University of Oslo, P.O. Box 1029 Blindern, N-0315 Oslo, Norway}

\date{Accepted XXX. Received YYY, in original form ZZZ}
\pubyear{\the\year{}}

\begin{document}
\label{firstpage}
\pagerange{\pageref{firstpage}--\pageref{lastpage}}
\maketitle

\begin{abstract}
We present observations of the Eagle (M16) and Omega (M17) nebulae with the CO Mapping Array Project (COMAP) in eight bands between 26 and 34\,GHz, together with hydrogen radio recombination lines (RRLs). Combining the 4.5\,arcmin COMAP continuum maps with ancillary radio-to-infrared data, we investigate spinning dust in regions dominated by free--free emission. Spinning dust accounts for about 28 per cent of the modelled 30\,GHz flux density in M16 and 16 per cent in M17. The corresponding bootstrap significances are $>3.62\sigma$ and $2.44\sigma$. The spinning-dust brightness per unit dust optical depth is about three times higher in M17 than in M16. The emissivities agree within the uncertainties once we account for the stronger radiation field in M17. Of 19 dust templates, the stellar-continuum-corrected IRAC 8\,$\upmu$m map best traces the diffuse emission in all eight COMAP bands. After subtraction of free--free emission and the background, the microwave residuals follow infrared structures bright in polycyclic aromatic hydrocarbon emission both within and beyond the fitted region. The M16 RRL ratio is compatible with local thermodynamic equilibrium (LTE), and the line-to-continuum analysis gives an electron temperature of $8360\pm550$\,K. The M17 ratio is inconsistent with an optically thin LTE description. In both apertures, the known stellar populations can supply the ionizing photons required by the fitted free--free emission. The COMAP observations link the microwave excess to illuminated material rich in small grains even where free--free emission dominates.
\end{abstract}

\begin{keywords}
dust, extinction -- \ion{H}{ii} regions -- ISM: individual objects: M16, M17 -- radio continuum: ISM -- radio lines: ISM
\end{keywords}

\section{Introduction}\label{sec:introduction}

Anomalous microwave emission (AME) is a component of Galactic emission observed at frequencies of approximately 10--60\,GHz \citep[see][for a review]{Dickinson2018}. First identified in observations of microwave foregrounds \citep{Kogut1996,Leitch1997}, it has since been measured towards molecular clouds \citep{Scaife2009,Tibbs2010,Vidal2011}, \ion{H}{ii} regions, photodissociation regions (PDRs), and diffuse interstellar material \citep[e.g.,][]{Casassus2006,Dickinson2007,Casassus2008,planck2013-XV,Poidevin2023}. Extragalactic examples include a star-forming region in NGC~6946 \citep{Murphy2010} and the integrated emission of M31 \citep{fernandeztorreiro2024}. The leading explanation is electric-dipole radiation from rapidly rotating very small dust grains, commonly referred to as spinning dust \citep{Draine1998a,Draine1998b,Ali-Hamoud2009,Silsbee2011}. Polycyclic aromatic hydrocarbons (PAHs) were proposed as plausible carriers because they belong to the population of very small particles capable of producing microwave rotational emission \citep{Draine1998a,Draine1998b,Ysard2010a}. Their identification as the dominant carriers remains uncertain. Comparisons with infrared observations have challenged a direct association with PAH abundance \citep{Hensley2016}, and alternative models include rotational emission from nanosilicate grains (\citealp{Hensley2017}; \citealp{hoang2016silicates,maciaescatllar2020}). Magnetic-dipole emission from magnetic grain material has also been proposed as an explanation for AME \citep{Draine1999,Draine2013}. In this work, we use spinning dust to mean rotational electric-dipole emission, regardless of grain composition.

\begin{figure*}
    \centering
    \includegraphics[width=\linewidth]{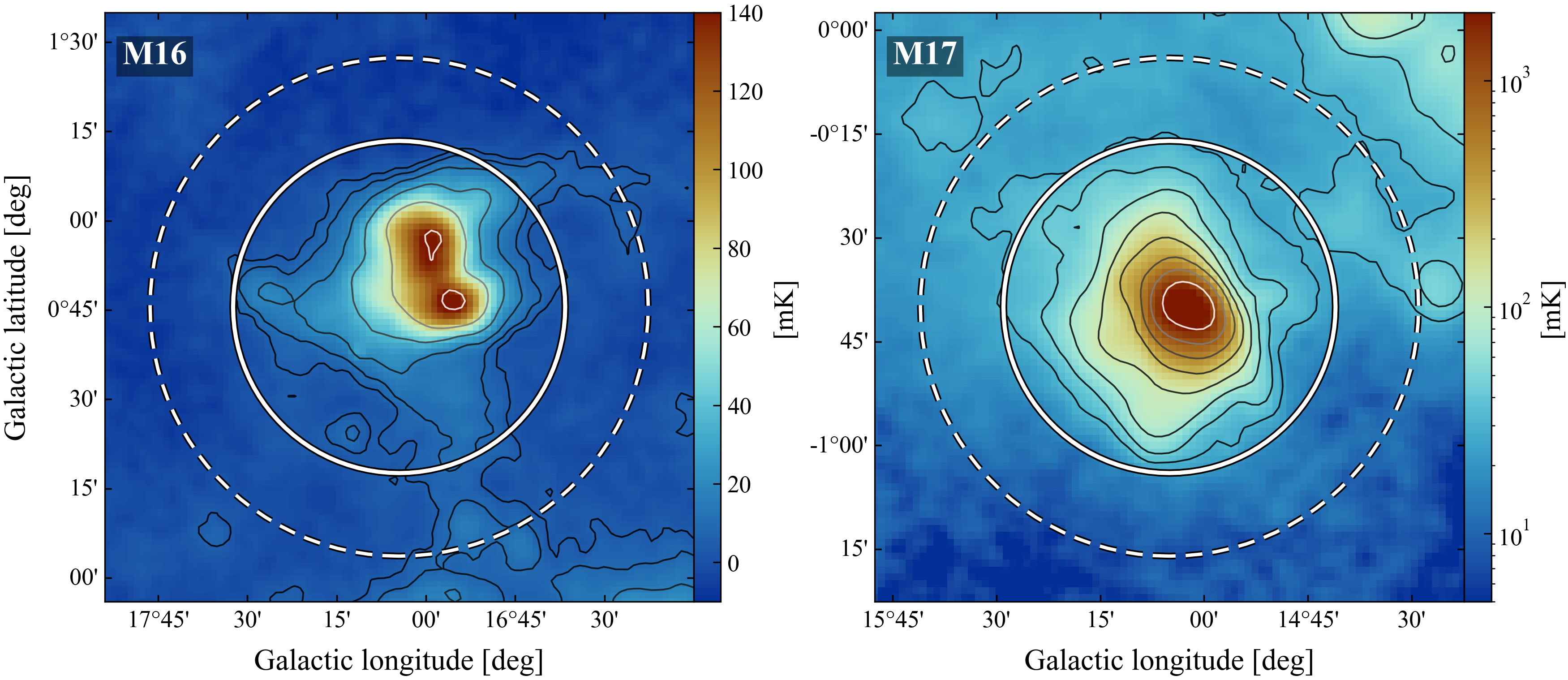}
    \caption{COMAP 30.5\,GHz maps of the M16 (left) and M17 (right) regions, shown here at 5\,arcmin resolution. The brightness-temperature scale is linear for M16 and logarithmic for M17, which has a larger dynamic range. A constant positive offset is applied to the M17 map for visualization only. Contours, calculated from the maps before the display offset was applied, are shown at 4.375, 8.75, 17.5, 35, 70, and 140\,mK for M16 and at 12.5, 25, 50, 100, 200, 400, 800, and 1600\,mK for M17. The solid circles indicate the source apertures listed in Table~\ref{tab:apertures}, while the dashed circles indicate the outer boundaries of the corresponding background annuli. In both regions, the inner radius of the background annulus coincides with the source-aperture radius.}
    \label{fig:comap-observations}
\end{figure*}

Identifying the particles responsible for spinning dust and the environments in which they emit requires both spectral and spatial information. The rotational spectrum depends on the grain size distribution and electric dipole moments, together with the gas density, temperature, ionization state, and radiation field \citep{Draine1998b,Ali-Hamoud2009,Ysard2011}. PAH bands and emission from stochastically heated small grains contribute strongly in the mid-infrared, while the far-infrared and submillimetre continuum primarily traces larger grains close to thermal equilibrium \citep{Tielens2008,Draine_book}. The brightness of these tracers depends on both the amount of emitting material and its illumination, so a spatial correlation alone does not identify the spinning-dust carrier \citep{Ysard2010b,Hensley2016}. Resolved observations of $\rho$~Ophiuchi and other nearby clouds have found variations in the microwave-to-infrared relationship and in the spinning-dust spectrum \citep{Casassus2008,Casassus2020,Harper2025}.

In massive star-forming regions, the microwave emission may trace PAH-bright boundaries between ionized and molecular gas, warmer dust structures, or more extended molecular material. Ultraviolet radiation from O and early B stars ionizes the surrounding gas, producing \ion{H}{ii} regions that emit free--free continuum and radio recombination lines (RRLs). Beyond the ionization fronts, far-ultraviolet photons penetrate predominantly neutral material and regulate the heating and chemistry of PDRs \citep{Draine_book}. The radiation field affects the charge, excitation, and survival of small grains and PAHs, so the infrared morphology can vary across the boundary between ionized and molecular gas \citep{Tielens2008,Povich2007,Flagey2011}. In the Orion Bar, JWST resolves the aromatic bands and molecular hydrogen lines across the irradiated interface \citep{peeters2024}. These variations make \ion{H}{ii} regions useful environments for investigating the origin of spinning dust. However, their bright free--free continuum can dominate the microwave morphology and obscure a weaker dust-correlated component (e.g., \citealt{Dickinson2007,Rennie2022}). At 15\,GHz, for example, observations of S140 and S235 show that most of the excess seen by \textit{Planck} arises on scales larger than 10\,arcmin \citep{perrott2013ame}. RRL measurements provide additional constraints on the gas through line ratios and line-to-continuum temperatures, while the free--free luminosity constrains the rate of ionization sustained by the stellar population under assumptions about ionization balance, dust absorption, and photon escape \citep{Draine_book}.

In this work we present observations of M16 and M17 with the CO Mapping Array Project (COMAP) Pathfinder between 26 and 34\,GHz, at an angular resolution of 4.5\,arcmin \citep{Cleary2022,Lamb2022}. This is the second paper in the COMAP Galactic science series, following \citet[][Paper~I]{Harper2025}. We combine the COMAP observations with radio-to-infrared data to study the spinning-dust spectrum and its dependence on the local dust environment. Aperture photometry gives the integrated spectral energy distributions (SEDs) of both nebulae. We fit these SEDs to measure the spinning-dust contribution and compare its emissivity relative to different infrared tracers. In the surrounding diffuse field, we exclude the brightest sources and fit radio and infrared templates to identify which dust tracer best follows the microwave emission. After subtracting free--free emission and large-scale backgrounds from the COMAP maps, we compare the remaining emission with high-resolution infrared images of both nebulae. The hydrogen RRL ratios test the assumption of local thermodynamic equilibrium (LTE) used to infer electron temperatures from the line-to-continuum ratios.

This paper is organized as follows. Section~\ref{sec:targets} introduces M16 and M17 and their central clusters. Section~\ref{sec:data} describes the COMAP observations and ancillary data. Section~\ref{sec:photometry} presents the aperture photometry, spectral modelling, and spinning-dust emissivity measurements. Section~\ref{sec:template-fitting} investigates the spatial association between the microwave and infrared emission through diffuse-field template fitting. Section~\ref{sec:rrl} presents the RRL analysis, LTE tests, and electron-temperature estimates. Section~\ref{sec:lyman} examines the ionizing-photon budgets and compares the nebular requirements with the ionizing output of the stellar populations. We summarize our conclusions in Section~\ref{sec:conclusions}.

\section{The Eagle and Omega nebulae}\label{sec:targets}

M16, the Eagle Nebula, is a nearby massive star-forming region associated with the young cluster NGC~6611 \citep{Oliveira2008}, at a distance of 1.71\,kpc \citep{Stoop2023}. NGC~6611 has two stellar populations aged $1.3\pm0.2$ and $7.5\pm0.4$\,Myr \citep{Stoop2023}. Its brightest members include about 12 O stars and 50 early B stars \citep{Michalska2023}. The most prominent structures in M16 are the ``Pillars of Creation'', where dense molecular material is exposed to radiation from the cluster \citep{Hester1996A,Karim2023}. The pillars form part of a larger complex bordering the ionized cavity. \textit{Herschel} observations reveal a dust-temperature gradient extending into the molecular cloud, tracing the influence of the cluster on the surrounding material \citep{Hill2012}. The dust emission changes substantially with wavelength. \citet{Flagey2011} identified a warm inner shell whose infrared spectrum differs from that of the surrounding PDRs and tested whether changes in the grain size distribution or the heating mechanism could explain the difference. We can therefore compare the microwave emission with the infrared emission from both the inner shell and the illuminated cloud surfaces.

M17, the Omega Nebula, contains the young massive cluster NGC~6618, at a distance of 1.67\,kpc, similar to that of the Eagle Nebula \citep{Stoop2024}. NGC~6618 is likely younger than 1\,Myr and contains at least 15 O stars and over 100 B stars \citep{Stoop2024}. The OB stars in M17 emit about five times as many ionizing photons as those in M16 \citep{Binder2018}, consistent with the stronger radiation field we infer in M17 (Section~\ref{sec:emissivities}). Water masers trace ongoing star formation in M17 \citep{Chibueze2016}. Its bright ionized region lies next to the M17-SW molecular cloud, with a PDR between the ionized gas and the dense molecular cloud \citep{Pellegrini2007,Klein2023}. \citet{Povich2007} showed that the infrared emission separates into distinct spatial components, including PAH-bright structures around the ionized region. Spectral mapping by \citet{Yamagishi2016} found strong PAH emission between the ionized and molecular gas, together with local variations in band ratios associated with changes in PAH charge and molecular structure. The wider complex contains an extended population of young stellar objects \citep{Povich2009}, and compact radio sources contribute additional structure towards the nebula \citep{Yanza2022}. We compare our electron temperatures and line properties with earlier RRL measurements of both nebulae \citep{Higgs1979,Johnson1998,Quireza2006}.

The \textit{Planck} study of Galactic AME candidates reported a significant excess towards M16, while the fitted component towards M17 had a low formal significance \citep{planck2013-XV}. The addition of QUIJOTE measurements at 11, 13, 17, and 19\,GHz strengthened the spectral evidence in both regions, although \citet{Poidevin2023} classified M17 as ``semi-significant'' because optically thick emission from ultracompact \ion{H}{ii} regions could contribute to the inferred excess. More recently, \citet{Cepeda-Arroita2025} have obtained improved constraints on the M16 spinning-dust spectrum using additional low-frequency observations. Their Galactic sample included new AME candidates identified using the amplitude map of \citet{Hoerning2026}. At degree-scale resolution, however, the bright nebulae, their interfaces, and surrounding diffuse material are blended. Arcminute-resolution observations are needed to establish which structures contribute to the microwave excess and how their emission relates to the local dust environment.

\section{Data}\label{sec:data}
\begin{table}
\centering
\caption{Data used in this work. Frequencies are nominal central values.}
\label{tab:ancillary}
\footnotesize
\setlength{\tabcolsep}{2pt}
\renewcommand{\arraystretch}{1.08}

\begin{tabular*}{\columnwidth}{
    @{\extracolsep{\fill}}
    lc
    r@{\extracolsep{0pt}\,}l
    @{\extracolsep{\fill}}
    ccc@{}
}
\toprule
\toprule
Survey/instrument
& \begin{tabular}[c]{@{}c@{}}
    Freq. \\ {[GHz]}
  \end{tabular}
& \multicolumn{2}{c}{Wavelength}
& \begin{tabular}[c]{@{}c@{}}
    Angular \\ resolution
  \end{tabular}
& \begin{tabular}[c]{@{}c@{}}
    Cal. \\ {[\%]}
  \end{tabular}
& Ref. \\
\midrule

Effelsberg
& 2.695
& 11.1 & \si{\centi\metre}
& 4.3\,arcmin
& 10
& (1) \\

Parkes
& 4.85
& 6.2 & \si{\centi\metre}
& 4.1\,arcmin
& 10
& (2) \\

Nobeyama
& 10.0
& 3.0 & \si{\centi\metre}
& 2.7\,arcmin
& 10
& (3) \\

\addlinespace[0.3em]
COMAP
& 26.5
& 11.3 & \si{\milli\metre}
& 4.5\,arcmin
& 5.0
& (4) \\

& 27.5
& 10.9 & \si{\milli\metre}
& 4.5\,arcmin
& 5.0
& \\

& 28.5
& 10.5 & \si{\milli\metre}
& 4.5\,arcmin
& 5.0
& \\

& 29.5
& 10.2 & \si{\milli\metre}
& 4.5\,arcmin
& 5.0
& \\

& 30.5
& 9.8 & \si{\milli\metre}
& 4.5\,arcmin
& 5.0
& \\

& 31.5
& 9.5 & \si{\milli\metre}
& 4.5\,arcmin
& 5.0
& \\

& 32.5
& 9.2 & \si{\milli\metre}
& 4.5\,arcmin
& 5.0
& \\

& 33.5
& 8.9 & \si{\milli\metre}
& 4.5\,arcmin
& 5.0
& \\

\addlinespace[0.3em]
ACT
& 98.0
& 3.1 & \si{\milli\metre}
& 2.1\,arcmin
& 3.0
& (5) \\

ACT--\textit{Planck}
& 150
& 2.0 & \si{\milli\metre}
& 1.4\,arcmin
& 3.0
& \\

& 220
& 1.4 & \si{\milli\metre}
& 1.0\,arcmin
& 5.0
& \\

\addlinespace[0.3em]
\textit{Planck} HFI
& 353
& 0.8 & \si{\milli\metre}
& 4.9\,arcmin
& 3.0
& (6) \\

& 545
& 0.6 & \si{\milli\metre}
& 4.7\,arcmin
& 6.1
& \\

& 857
& 0.3 & \si{\milli\metre}
& 4.4\,arcmin
& 6.4
& \\

\addlinespace[0.3em]
\textit{Herschel} SPIRE
& 600
& 500 & \si{\micro\metre}
& 36.6\,arcsec
& 7.0
& (7) \\

& 857
& 350 & \si{\micro\metre}
& 25.2\,arcsec
& 7.0
& \\

& $1.20\times10^3$
& 250 & \si{\micro\metre}
& 18.1\,arcsec
& 7.0
& \\

\addlinespace[0.3em]
AKARI
& $1.87\times10^3$
& 160 & \si{\micro\metre}
& 61\,arcsec
& 8.9
& (8) \\

& $2.14\times10^3$
& 140 & \si{\micro\metre}
& 58\,arcsec
& 8.9
& \\

& $3.33\times10^3$
& 90 & \si{\micro\metre}
& 39\,arcsec
& 8.9
& \\

& $4.61\times10^3$
& 65 & \si{\micro\metre}
& 37\,arcsec
& 8.9
& \\

\addlinespace[0.3em]
IRAS (IRIS)
& $3.00\times10^3$
& 100 & \si{\micro\metre}
& 4.3\,arcmin
& 13.5
& (9) \\

& $5.00\times10^3$
& 60 & \si{\micro\metre}
& 4.0\,arcmin
& 10.4
& \\

& $12.0\times10^3$
& 25 & \si{\micro\metre}
& 3.8\,arcmin
& 15.1
& \\

& $25.0\times10^3$
& 12 & \si{\micro\metre}
& 3.8\,arcmin
& 5.1
& \\

\addlinespace[0.3em]
WISE
& $13.6\times10^3$
& 22 & \si{\micro\metre}
& 12\,arcsec
& 5.7
& (10) \\

& $25.0\times10^3$
& 12 & \si{\micro\metre}
& 6.5\,arcsec
& 4.5
& \\

& $65.2\times10^3$
& 4.6 & \si{\micro\metre}
& 6.4\,arcsec
& 2.8
& \\

& $88.2\times10^3$
& 3.4 & \si{\micro\metre}
& 6.1\,arcsec
& 2.4
& \\

\addlinespace[0.3em]
\textit{Spitzer} MIPS
& $12.5\times10^3$
& 24 & \si{\micro\metre}
& 6.0\,arcsec
& 4
& (11) \\

\addlinespace[0.3em]
\textit{Spitzer} IRAC
& $37.5\times10^3$
& 8.0 & \si{\micro\metre}
& 1.98\,arcsec
& 10
& (12) \\

& $83.3\times10^3$
& 3.6 & \si{\micro\metre}
& 1.66\,arcsec
& 10
& \\

\bottomrule
\end{tabular*}

\smallskip
\begin{minipage}{\columnwidth}
\footnotesize
\textbf{References:}
(1) \citet{Reich1984,Reich1990,Furst1990}.
(2) \citet{Haynes1978}.
(3) \citet{Handa1987}.
(4) \citet{Cleary2022,Rennie2022}.
(5) \citet{Naess2025}.
(6) \citet{planck2016-l03}.
(7) \citet{Griffin2010}.
(8) \citet{Doi2015,Takita2015}.
(9) \citet{Neugebauer1984,Miville-Deschenes2005}.
(10) \citet{Wright2010}.
(11) \citet{Rieke2004}.
(12) \citet{Fazio2004}.
\end{minipage}
\end{table}

Our data include continuum maps spanning 2.695\,GHz to 3.4\,$\upmu$m and hydrogen RRLs from COMAP. For aperture photometry, we matched the maps to a target FWHM of 5\,arcmin on a Galactic plate carr\'ee (CAR) grid with 2\,arcmin pixels, approximating the beams as circular Gaussians and accounting for pixel smoothing. Unit conversions and calibration uncertainties were applied before either aperture photometry or template fitting. Table~\ref{tab:ancillary} lists the COMAP and ancillary data used in this work, including their frequencies, native angular resolutions, and adopted calibration uncertainties.

\subsection{COMAP instrument and data processing}\label{sec:comap}

The CO Mapping Array Project (COMAP) was designed to study the distribution of molecular gas over cosmic time through intensity mapping of redshifted CO emission \citep{Cleary2022}. The COMAP Pathfinder targets the CO(1--0) line at redshifts $z\simeq2.4$--3.4 using a 19-feed spectroscopic radiometer mounted on a 10.4\,m telescope at the Owens Valley Radio Observatory. It operates between 26 and 34\,GHz, recording a single circular polarization with a native spectral resolution of approximately 2\,MHz and an angular resolution of 4.5\,arcmin \citep{Lamb2022}. These capabilities also enable observations of Galactic continuum and spectral-line emission \citep{Rennie2022}. Hydrogen radio recombination lines (RRLs) within the observing band were extracted from the same observations, with their processing and stacking described separately in Section~\ref{sec:rrl}.

We followed the calibration, data selection, and continuum reduction procedures described by \citet{Harper2025}, building on the COMAP Galactic pipeline presented by \citet{Rennie2022}. These include the removal of atmospheric emission, filtering of low-frequency noise, continuous gain correction \citep{lunde2026}, and destriping map-making \citep{Delabrouille1998,Sutton2010}. The 5 per cent absolute calibration uncertainty adopted from \citet{Harper2025} includes the beam uncertainty and is largely common to all eight bands. The principal difference in the continuum map production is the frequency binning. We averaged the calibrated spectra into eight 1\,GHz-wide bands centred at 26.5, 27.5, 28.5, 29.5, 30.5, 31.5, 32.5, and 33.5\,GHz. The analysis of \citet{Harper2025} used four 2\,GHz-wide bands. Our narrower bands provide finer sampling of the microwave spectrum, although the measurements in different bands are not statistically independent. For Barnard~30, \citet{Harper2025} estimated the inter-band noise covariance from residual maps after subtracting fitted free--free and dust templates, finding correlation coefficients of approximately 0.75--0.95. In the SED likelihood we used the midpoint of this range, $\rho=0.85$, for every pair of distinct COMAP bands in both fields. Section~\ref{sec:photometry} describes the construction of the covariance matrix.

\subsection{COMAP observations of M16 and M17}\label{sec:comap-observations}

M16 and M17 were observed as part of the COMAP Galactic plane survey during two observing seasons. Observations of M16 were taken from 2025 April 25 to 2025 October 14 and those of M17 from 2026 March 19 to 2026 April 10. We combined eight survey patches to produce a continuous map of the field. Each observation consisted of a Lissajous scan lasting approximately 12\,minutes, centred at a fixed azimuth and elevation, with the source drifting through the telescope field of view. The scans covered approximately $2.8^\circ\times4.0^\circ$ in Galactic longitude and latitude. Of the 75.5\,hours of observations, 68\,hours passed the data-quality cuts. Fourteen feeds contributed to the maps. Adding the integration times from all feeds within a radius of 30\,arcmin around each source gave 20.2\,feed-hours for M16 and 29.4\,feed-hours for M17, or an average of 1.4 and 2.1\,hours per feed, respectively.

The 5\,arcmin COMAP maps used for photometry have centres at $(\ell,b)=(17.0,0.7)$\,deg for M16 and $(15.1,-0.75)$\,deg for M17. To estimate the rms noise, we generated Monte Carlo realizations from the supplied pixel uncertainties, assuming independent noise in the native pixels. We smoothed and reprojected each realization in the same way as the data. The median propagated rms within the apertures in Table~\ref{tab:apertures} is 0.72--0.85\,mK for M16 and 1.72--1.91\,mK for M17, where the ranges cover the eight COMAP bands. These values are in Rayleigh--Jeans brightness temperature and do not include calibration uncertainty. The RRL processing and noise propagation are described in Section~\ref{sec:rrl-spectra}. Figure~\ref{fig:comap-observations} shows the COMAP 30.5\,GHz maps and the apertures used for the photometry. M16 has extended emission with several bright features, while the emission from M17 is brighter and more centrally concentrated. Both maps show diffuse emission around the nebulae. The apertures in Section~\ref{sec:photometry} define the regions over which we integrated the nebular emission. A separate mask selects the surrounding diffuse emission for the template fits (Section~\ref{sec:template-fitting}).

\subsection{Ancillary data}\label{sec:ancillary}

Together with COMAP, the radio, submillimetre, and infrared maps constrain the continuum spectrum and trace the spatial distributions of ionized gas and dust. The ancillary maps supply the free--free and dust templates for the diffuse field around M16 and M17. At radio frequencies, we used the Effelsberg 2.695\,GHz survey \citep{Reich1984,Reich1990,Furst1990}, the Parkes 4.85\,GHz survey \citep{Haynes1978}, and the Nobeyama 10\,GHz survey \citep{Handa1987}. Their native beams are comparable to, or smaller than, the COMAP beam. These maps anchor the free--free spectrum below the COMAP band and reduce its degeneracy with a broad spinning-dust component near 20--40\,GHz. They also provide independent continuum measurements for the RRL line-to-continuum analysis.

For the aperture photometry we used the ACT-only map at 98\,GHz to avoid CO($J=1\!\rightarrow\!0$) emission in the \textit{Planck} 100\,GHz band \citep{planck2013-p03a}. At 150 and 220\,GHz we used the ACT--\textit{Planck} coadds \citep{Naess2025}. We excluded the individual \textit{Planck} 100, 143, and 217\,GHz maps from the SED fits. These bands sample the transition from radio continuum to thermal-dust emission. At higher frequencies, we used the \textit{Planck} HFI maps from release R3.01 at 353, 545, and 857\,GHz \citep{planck2016-l03}. The 353\,GHz map includes only polarization-sensitive bolometers. Together with the \textit{Herschel}/SPIRE maps at 250, 350, and 500\,$\upmu$m \citep{Griffin2010}, these maps trace the long-wavelength side of the thermal-dust spectrum. The AKARI all-sky maps at 65, 90, 140, and 160\,$\upmu$m \citep{Doi2015,Takita2015} and the IRIS reprocessing of the IRAS maps at 12, 25, 60, and 100\,$\upmu$m \citep{Neugebauer1984,Miville-Deschenes2005} extend the coverage into the far- and mid-infrared. The far-infrared bands sample the thermal-dust maximum, while the shorter-wavelength IRIS bands trace warmer dust and emission from stochastically heated small grains.

The shorter-wavelength coverage includes WISE at 3.4, 4.6, 12, and 22\,$\upmu$m \citep{Wright2010}, \textit{Spitzer}/IRAC at 3.6 and 8\,$\upmu$m \citep{Fazio2004}, and \textit{Spitzer}/MIPS at 24\,$\upmu$m \citep{Rieke2004}. These bands contain different contributions from stellar continuum, PAH features, and warm-dust emission. We used them as candidate dust templates and to form the emissivity ratios described in Section~\ref{sec:emissivities} and listed in Table~\ref{tab:sd-emissivity}. The high-resolution IRAC maps allow the microwave morphology to be compared with the infrared structure of the PDRs. To reduce the stellar contribution to the 8\,$\upmu$m emission, we combined the stellar-continuum scaling of \citet{Helou2004} with the IRAC extended-source calibration corrections:
\begin{equation}
    I_{8,{\rm dust}} = 0.74I_8 - 0.232\,(0.91I_{3.6}),
    \label{eq:irac-dust}
\end{equation}
where $I_8$ and $I_{3.6}$ are the input surface-brightness maps, expressed in the same units before correction for extended emission. The factors 0.74 and 0.91 correct the respective bands for extended emission, following the IRAC Instrument Handbook \citep[Section~8.2.3, Table~8.2]{IRACHandbook2021}, while the coefficient 0.232 estimates the stellar emission at 8\,$\upmu$m from that at 3.6\,$\upmu$m \citep{Helou2004}. \citet{Lu2014} used the same calibration factors and stellar-continuum scaling. The 3.6\,$\upmu$m band can contain non-stellar emission, so the stellar correction is approximate and $I_{8,{\rm dust}}$ does not isolate PAH emission \citep{Helou2004,Lu2014}.

\section{Aperture photometry and spectral modelling}\label{sec:photometry}

We measured the aperture fluxes on the 2\,arcmin grid described in Section~\ref{sec:data}, excluding saturated pixels and areas without coverage.

\subsection{Photometric measurements}\label{sec:apertures}

The COMAP morphology guided our choice of circular apertures for M16 and M17. We kept the same apertures at every frequency. Table~\ref{tab:apertures} lists their centres and radii, and Fig.~\ref{fig:comap-observations} shows their locations. Each aperture is surrounded by a background annulus extending from $r_{\rm ap}$ to $r_{\rm out}=1.5r_{\rm ap}$. For a Rayleigh--Jeans brightness-temperature map, the background-subtracted flux density is
\begin{equation}
    S_\nu =
    \frac{2k_{\rm B}\nu^2}{c^2}
    \int_{\Omega_{\rm ap}}
    \left[T_\nu(\boldsymbol{\Omega})
    -T_{\nu,{\rm bkg}}(\boldsymbol{\Omega})\right]
    {\rm d}\Omega,
    \label{eq:aperture-photometry}
\end{equation}
where $\Omega_{\rm ap}$ is the solid angle of the source aperture, $T_\nu$ is the measured brightness temperature, $T_{\nu,{\rm bkg}}$ is the estimated background temperature, $k_{\rm B}$ is the Boltzmann constant, and $c$ is the speed of light. We evaluated equation~(\ref{eq:aperture-photometry}) in SI units and converted the resulting flux densities to Jy using $1\,{\rm Jy}=10^{-26}\,{\rm W\,m^{-2}\,Hz^{-1}}$. Maps supplied in thermodynamic temperature or surface-brightness units were converted to flux density per pixel before summation.

At each frequency we fitted one offset and one slope to all valid pixels in the annulus around each nebula. We restricted the gradient to Galactic latitude to account for the rise in brightness towards the Galactic plane while limiting the removal of diffuse emission. The background model is
\begin{equation}
    F_{\nu,{\rm bkg}}(y)=F_{\nu,0}+g_{\nu,y}(y-y_0),
    \label{eq:aperture-background}
\end{equation}
where $F_{\nu,{\rm bkg}}$ is the background flux density per pixel, $F_{\nu,0}$ is the fitted offset at the aperture centre, and $g_{\nu,y}$ is the fitted gradient. The pixel coordinate $y$ corresponds locally to Galactic latitude, and $y_0$ is the coordinate of the aperture centre. The fitted background was evaluated over the valid source pixels and subtracted from the aperture sum.

\begin{table}
    \centering
    \caption{Circular apertures and background annuli used for M16 and M17.}
    \label{tab:apertures}
    \begin{tabularx}{\columnwidth}{@{}l*{5}{>{\centering\arraybackslash}X}@{}}
        \toprule
        \toprule
        Region & $\ell$ & $b$ & $r_{\rm ap}$ & $r_{\rm out}$ & $\Delta r$ \\
               & deg & deg & arcmin & arcmin & arcmin \\
        \midrule
        M16 & 17.075 & $+0.758$ & 27.9 & 41.85 & 13.95 \\
        M17 & 15.083 & $-0.667$ & 24 & 36 & 12 \\
        \bottomrule
    \end{tabularx}
    \begin{tablenotes}
    \item[]\hspace{-0.2em}\textbf{Notes:} The background annulus extends from $r_{\rm ap}$ to $r_{\rm out}$, with radial width $\Delta r = r_{\rm out}-r_{\rm ap}$.
    \end{tablenotes}
\end{table}

We propagated the uncertainty of the fitted annular background into the aperture sum. Assuming independent pixel errors with a common variance in the aperture and its annulus and adding the calibration uncertainty in quadrature, we obtained
\begin{equation}
    \begin{aligned}
        \sigma_{S_\nu}^{2} &=
        \sigma_{\rm bkg}^{2}\!\left(N_{\rm ap}+\sum_{j\in\mathcal B} w_j^2\right)
        +(\delta_\nu S_\nu)^2, \\
        w_j &= N_{\rm ap}\!\left[
            \frac{1}{N_{\rm bkg}}+
            \frac{(\bar y_{\rm ap}-\bar y_{\rm bkg})(y_j-\bar y_{\rm bkg})}{D_y}
        \right].
    \end{aligned}
    \label{eq:photometry-uncertainty}
\end{equation}
Here $\sigma_{S_\nu}$ is the uncertainty in the background-subtracted flux density $S_\nu$, and $\delta_\nu$ is the fractional calibration uncertainty listed in Table~\ref{tab:ancillary}. The source aperture contains $N_{\rm ap}$ valid pixels, and $\mathcal B$ denotes the set of $N_{\rm bkg}$ valid pixels in the background annulus. The weight $w_j$ gives the contribution of annulus pixel $j$ to the fitted background summed over the aperture. The coordinate $y_j$ is its latitude-axis pixel coordinate, $\bar y_{\rm ap}$ and $\bar y_{\rm bkg}$ are the mean coordinates of the valid pixels in the aperture and annulus, and $D_y=\sum_{j\in\mathcal B}(y_j-\bar y_{\rm bkg})^2$. We estimated the per-pixel variance $\sigma_{\rm bkg}^2$ by dividing the sum of squared annulus residuals by $N_{\rm bkg}-2$, accounting for the fitted offset and slope. The resulting background-subtracted flux densities and their uncertainties are listed in Table~\ref{tab:sed-photometry}. Correlations between the COMAP frequency bands were included separately in the spectral likelihood described in Section~\ref{sec:sed-model}.

\begin{table}
\centering
\caption{Aperture-photometry flux densities of M16 and M17.}
\label{tab:sed-photometry}
\footnotesize
\setlength{\tabcolsep}{0.8pt}
\begin{tabularx}{\columnwidth}{
@{}
l
@{\hspace{2pt}}
c
@{\hspace{5pt}}
>{\centering\arraybackslash}X
>{\centering\arraybackslash}X
@{}
}
\toprule
\toprule
Survey/band & \shortstack{Frequency\\{[GHz]}} & \shortstack{$S_\nu$ (M16)\\{[Jy]}} & \shortstack{$S_\nu$ (M17)\\{[Jy]}} \\
\midrule
Effelsberg & 2.695 & $157\pm16$ & $680\pm68$ \\
Parkes & 4.85 & $146\pm15$ & $542\pm54$ \\
Nobeyama & 10.0 & $126\pm13$ & $602\pm60$ \\
COMAP & 26.5 & $152\pm8$ & $627\pm31$ \\
COMAP & 27.5 & $152\pm8$ & $630\pm32$ \\
COMAP & 28.5 & $150\pm8$ & $621\pm31$ \\
COMAP & 29.5 & $148\pm8$ & $621\pm31$ \\
COMAP & 30.5 & $149\pm8$ & $628\pm31$ \\
COMAP & 31.5 & $149\pm8$ & $628\pm31$ \\
COMAP & 32.5 & $148\pm7$ & $622\pm31$ \\
COMAP & 33.5 & $147\pm7$ & $616\pm31$ \\
ACT & 98.0 & $117\pm4$ & $448\pm14$ \\
ACT--\textit{Planck} & 150 & $202\pm7$ & $556\pm17$ \\
ACT--\textit{Planck} & 220 & $617\pm33$ & $857\pm49$ \\
\textit{Planck} HFI& 353 & $(2.41\pm0.09)\times10^{3}$ & $(2.62\pm0.13)\times10^{3}$ \\
\textit{Planck} HFI& 545 & $(8.67\pm0.56)\times10^{3}$ & $(9.47\pm0.70)\times10^{3}$ \\
SPIRE 500\,$\upmu$m & 600 & $(1.06\pm0.08)\times10^{4}$ & $(1.18\pm0.10)\times10^{4}$ \\
SPIRE 350\,$\upmu$m & 857 & $(2.93\pm0.21)\times10^{4}$ & $(3.58\pm0.28)\times10^{4}$ \\
\textit{Planck} HFI& 857 & $(3.00\pm0.20)\times10^{4}$ & $(3.76\pm0.28)\times10^{4}$ \\
SPIRE 250\,$\upmu$m & 1200 & $(6.90\pm0.50)\times10^{4}$ & $(9.69\pm0.73)\times10^{4}$ \\
AKARI N160 & 1870 & $(1.42\pm0.13)\times10^{5}$ & $(2.51\pm0.23)\times10^{5}$ \\
AKARI WIDE-L & 2140 & $(1.54\pm0.14)\times10^{5}$ & $(2.80\pm0.25)\times10^{5}$ \\
IRAS 100\,$\upmu$m & 3000 & $(1.76\pm0.24)\times10^{5}$ & $(3.58\pm0.48)\times10^{5}$ \\
AKARI WIDE-S & 3330 & $(1.78\pm0.16)\times10^{5}$ & $(3.99\pm0.36)\times10^{5}$ \\
AKARI N60 & 4610 & $(1.68\pm0.15)\times10^{5}$ & $(6.36\pm0.57)\times10^{5}$ \\
IRAS 60\,$\upmu$m & 5000 & $(1.27\pm0.13)\times10^{5}$ & $(3.38\pm0.35)\times10^{5}$ \\
IRAS 25\,$\upmu$m & 12000 & $(2.30\pm0.35)\times10^{4}$ & $(1.14\pm0.17)\times10^{5}$ \\
MIPS 24\,$\upmu$m & 12500 & $(2.05\pm0.18)\times10^{4}$ & -- \\
IRAS 12\,$\upmu$m & 25000 & $(5.19\pm0.27)\times10^{3}$ & $(2.54\pm0.13)\times10^{4}$ \\
IRAC 8\,$\upmu$m dust & 37500 & $(4.84\pm0.71)\times10^{3}$ & $(1.16\pm0.12)\times10^{4}$ \\
WISE 4.6\,$\upmu$m & 65200 & $(3.21\pm0.11)\times10^{3}$ & $(1.11\pm0.03)\times10^{4}$ \\
IRAC 3.6\,$\upmu$m & 83300 & $73.3\pm26.2$ & $608\pm63$ \\
WISE 3.4\,$\upmu$m & 88200 & $(1.47\pm0.12)\times10^{3}$ & $(1.16\pm0.04)\times10^{4}$ \\
\bottomrule
\end{tabularx}
\end{table}

\subsection{Spectral model}\label{sec:sed-model}

We fitted the same 24 bands in both nebulae, from 2.695\,GHz to 90\,$\upmu$m. Following previous COMAP Galactic analyses \citep{Rennie2022,Harper2025}, we modelled the integrated spectra of M16 and M17 as the sum of free--free, spinning-dust, and thermal-dust emission,
\begin{equation}
    S_{\rm tot}(\nu) =
    S_{\rm ff}(\nu) + S_{\rm sd}(\nu) + S_{\rm td}(\nu).
    \label{eq:sed-total}
\end{equation}
We assumed that the radio emission associated with the nebulae is predominantly thermal and did not include a separate synchrotron component. After background subtraction, the expected rms from CMB fluctuations at 150\,GHz is 1.6 per cent of the M16 flux density and 0.4 per cent of the M17 flux density. We omitted this term from the fit.

The free--free model follows \citet{Draine_book}. With $T_4=T_{\rm e}/(10^4\,{\rm K})$ and $\nu_{\rm GHz}=\nu/(1\,{\rm GHz})$, the Gaunt factor for hydrogen is
\begin{equation}
    g_{\rm ff} =
    \ln\!\left\{
    \exp\!\left[
    5.960-\frac{\sqrt{3}}{\pi}
    \ln\!\left(\nu_{\rm GHz}T_4^{-3/2}\right)
    \right]+{\rm e}
    \right\},
    \label{eq:gaunt-factor}
\end{equation}
and the free--free optical depth is
\begin{equation}
    \tau_{\rm ff} =
    5.468\times10^{-2}
    \left(\frac{T_{\rm e}}{\rm K}\right)^{-3/2}
    \nu_{\rm GHz}^{-2}
    \left(\frac{\rm EM}{\rm pc\,cm^{-6}}\right)
    g_{\rm ff},
    \label{eq:free-free-opacity}
\end{equation}
where $T_{\rm e}$ is the electron temperature and ${\rm EM}=\int n_{\rm e}^{2}\,{\rm d}l$ is the emission measure, with $n_{\rm e}$ the electron density and $l$ the distance along the line of sight. The corresponding flux density is
\begin{equation}
    S_{\rm ff}(\nu) =
    \frac{2k_{\rm B}\nu^2}{c^2}
    \Omega_{\rm ap}T_{\rm e}
    \left[1-\exp\!\left(-\tau_{\rm ff}\right)\right],
    \label{eq:free-free}
\end{equation}
where $\Omega_{\rm ap}$ is the aperture solid angle. We evaluated the free--free and thermal-dust flux densities in SI units and converted them to Jy as in Section~\ref{sec:apertures}. We fitted one aperture-averaged EM per region with a prior uniform in EM over $10^2<{\rm EM}/({\rm pc\,cm^{-6}})<10^8$. Given the degeneracy between electron temperature and emission measure in the optically thin continuum, we fixed $T_{\rm e}=8360$\,K for M16 and $T_{\rm e}=8000$\,K for M17 (Section~\ref{sec:rrl-lte}). The posterior uncertainties are conditional on these temperatures.

The spinning-dust component has a log-normal spectrum \citep{Stevenson2014_lognormal},
\begin{equation}
    S_{\rm sd}(\nu) =
    A_{\rm sd}\exp\!\left[
    -\frac{1}{2}
    \left(
    \frac{\ln(\nu/\nu_{\rm p,sd})}{W_{\rm sd}}
    \right)^2
    \right],
    \label{eq:spinning-dust}
\end{equation}
where $A_{\rm sd}$ is the peak flux density, $\nu_{\rm p,sd}$ is the peak frequency, and $W_{\rm sd}$ is the dimensionless logarithmic width. Calculations with \textsc{SpyDust} show that different grain shapes and gas properties can produce similar spectra \citep{zhang2025,Zhang2026M}. Our data sample the peak more closely than the wings. For both regions, we adopted a Gaussian prior on $\nu_{\rm p,sd}$ with mean 28\,GHz and standard deviation 15\,GHz. The Gaussian prior on $W_{\rm sd}$ had a mean of 0.4 and a standard deviation of 0.1, based on the fits of \citet{Cepeda-Arroita2021}. We truncated these priors at $10<\nu_{\rm p,sd}/{\rm GHz}<80$ and $0.05<W_{\rm sd}<2$, respectively. The prior on $A_{\rm sd}$ was uniform over $0<A_{\rm sd}/{\rm Jy}<10^8$. The fractional contribution of spinning dust at 30\,GHz is
\begin{equation}
    f_{\rm sd,30} =
    \frac{S_{\rm sd}(30\,{\rm GHz})}
    {S_{\rm tot}(30\,{\rm GHz})}.
    \label{eq:sd-fraction}
\end{equation}

We modelled the thermal-dust emission as an optically thin, single-temperature modified blackbody \citep{Hildebrand1983},
\begin{equation}
    S_{\rm td}(\nu) =
    \Omega_{\rm ap}\tau_{353}
    \left(\frac{\nu}{353\,{\rm GHz}}\right)^{\beta_{\rm d}}
    B_\nu(T_{\rm d}),
    \label{eq:thermal-dust}
\end{equation}
where $B_\nu(T_{\rm d})$ is the Planck function, $T_{\rm d}$ is the effective dust temperature, $\beta_{\rm d}$ is the emissivity index, and $\tau_{353}$ is the aperture-averaged optical depth at 353\,GHz. For both regions, we adopted Gaussian priors on $\beta_{\rm d}$ and $T_{\rm d}$ with means of 1.6 and 30\,K and standard deviations of 0.3 and 10\,K, respectively. The permitted ranges were $0.5<\beta_{\rm d}<3.5$ and $17<T_{\rm d}/{\rm K}<80$. The prior on $\tau_{353}$ was uniform over $10^{-10}<\tau_{353}<10^{-2}$.

We fitted the seven parameters of the SED model simultaneously for each region. For HFI, SPIRE, AKARI, and IRIS 100\,$\upmu$m, we calculated the thermal-dust colour corrections by integrating the modified blackbody over each fitted bandpass relative to its calibration spectrum. At each likelihood evaluation, we interpolated these corrections at the trial values of $T_{\rm d}$ and $\beta_{\rm d}$ and added the free--free and spinning-dust contributions evaluated at the nominal frequencies. In the Gaussian likelihood, the diagonal elements of the covariance matrix were the photometric variances derived in Section~\ref{sec:apertures}. The only non-zero off-diagonal terms were $C_{ij}=0.85\,\sigma_i\sigma_j$ for distinct COMAP bands, where $\sigma_i$ and $\sigma_j$ are the corresponding flux-density uncertainties (Section~\ref{sec:comap}). We sampled the posterior distributions using the affine-invariant ensemble sampler \texttt{emcee} \citep{Foreman-Mackey2013} with 200 walkers and 15\,000 steps per region, discarding the first 5000 steps as burn-in. Treating each walker as a chain, we obtained maximum split Gelman--Rubin statistics of $\hat R=1.0079$ for M16 and $1.0086$ for M17. We report the posterior medians and the corresponding 16th--84th-percentile intervals.

We compared maximum-likelihood fits with and without spinning dust ($A_{\rm sd}=0$), using the same photometric covariance and parameter bounds but omitting the Gaussian prior terms. The three criteria were the Akaike information criterion (AIC, \citealt{Akaike1974}), its small-sample correction (AICc, \citealt{Hurvich1989}), and the Bayesian information criterion (BIC, \citealt{Schwarz1978}). Each difference is the value for the model without spinning dust minus that for the full model. Positive values favour spinning dust. Under the null hypothesis, the spinning-dust amplitude lies at the boundary of its permitted range, and the peak frequency and width are undefined. We estimated the significance of the improvement in $\chi^2$ through a parametric bootstrap. For each region, we generated 20\,000 realizations of the best-fitting model without spinning dust, drawing the noise from the adopted covariance matrix, and refitted both models to each realization. Table~\ref{tab:sd-model-comparison} gives the results. We report $A_{\rm sd}/\sigma(A_{\rm sd})$ separately, where $\sigma(A_{\rm sd})$ is half the width of the central 68 per cent posterior interval.

\subsection{Integrated SEDs of M16 and M17}\label{sec:sed-results}

\begin{figure*}
    \centering
    \includegraphics[width=0.9\linewidth]{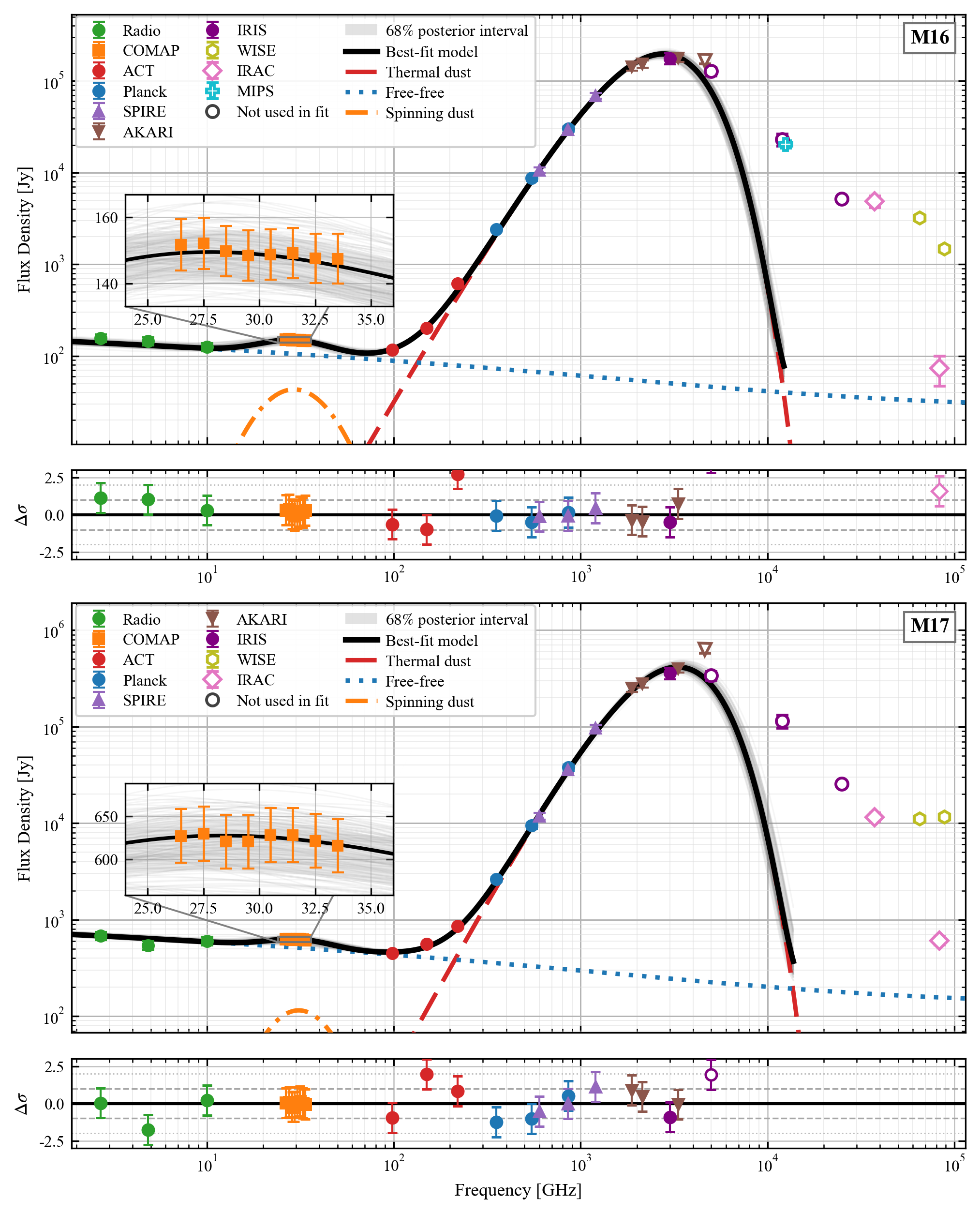}
    \caption{Integrated SEDs of M16 (top) and M17 (bottom). Filled points are included in the fit. Open points show measurements excluded from the fit. Thick black curves show the total model, coloured curves its components, and grey curves posterior realizations. Insets enlarge the COMAP band, and the lower panels show normalized residuals. Model curves are truncated before the short-wavelength regime, where the single-temperature dust model is not applicable.}
    \label{fig:seds}
\end{figure*}

Figure~\ref{fig:seds} shows the integrated SEDs of M16 and M17 and their fitted emission components. Free--free emission dominates the radio continuum, and thermal dust emission accounts for the rise into the far-infrared. Both spectra contain a microwave excess that is described by the spinning-dust component, with fitted peaks near 30\,GHz. Table~\ref{tab:sed-comparison} compares our fitted parameters with previous measurements. In Fig.~\ref{fig:seds}, the AKARI N60 point at 65\,$\upmu$m lies above the fitted dust spectrum in both nebulae, particularly in M17. At this wavelength, stochastically heated grains contribute appreciably to the emission and are not described by our single-temperature modified blackbody. We therefore excluded N60 and used AKARI WIDE-S (90\,$\upmu$m) as the shortest-wavelength band in both fits.

In our adopted fits, spinning dust contributes 28 per cent of the modelled flux density at 30\,GHz in M16 and 16 per cent in M17. The larger fractional excess in M16 makes it easier to distinguish from the underlying free--free emission, even though M17 has the higher total radio flux density. The fitted peak amplitudes have amplitude-to-uncertainty ratios of 4.9 and 3.0, respectively. Table~\ref{tab:sd-model-comparison} shows that the BIC favours the model including spinning dust over a model containing only free--free and thermal-dust emission. This preference is very strong in M16 ($\Delta{\rm BIC}=17.04$) and modest in M17 ($\Delta{\rm BIC}=2.27$). The parametric-bootstrap results show a similar difference between the two regions. For M16, none of the 20\,000 simulations under the no-spinning-dust model reproduced the observed improvement in $\chi^2$. This gives a 95 per cent upper limit of $p_{\rm boot}<1.5\times10^{-4}$, equivalent to a one-sided Gaussian significance of $Z_{\rm boot}>3.62$. For M17, $p_{\rm boot}=7.25\times10^{-3}$, corresponding to $2.44\sigma$. We recovered the microwave excess previously reported in the wider fields studied by \citet{planck2013-XV}, \citet{Poidevin2023}, and \citet{Cepeda-Arroita2025}. Our aperture diameters are approximately 56 and 48\,arcmin for M16 and M17, compared with 120\,arcmin in the literature analyses listed in Table~\ref{tab:sed-comparison}. The M16 peak frequency agrees with the previous estimates within their uncertainties.

We checked the sensitivity of the inferred spinning-dust fractions at 30\,GHz to several assumptions in the analysis. To test the circular Gaussian beam approximation, we repeated the aperture photometry and SED fits at 6\,arcmin resolution, where the additional smoothing reduces the influence of differences in the native beam shapes. Both regions retained a microwave excess, with a larger fractional contribution in M16. The ACT 98\,GHz measurement is the first point above the COMAP band. Omitting it from the fits reduced the median spinning-dust fraction from 28 to 25 per cent in M16 and from 16 to 11 per cent in M17, although the 68 per cent posterior intervals overlapped in both cases. In separate fits, we varied the assumed correlation between COMAP bands, setting $\rho$ to 0.75 and 0.95. To assess the effect of residual CMB fluctuations, we repeated the fits with an additional contribution of $\pm50\,\upmu{\rm K}_{\rm CMB}$. Both the covariance and CMB tests changed the inferred fractions by less than one percentage point.

\subsubsection{Synchrotron emission}\label{sec:sed-synchrotron}

At low frequencies, synchrotron emission within the apertures could bias our estimate of the free--free contribution at 30\,GHz. Adding a synchrotron component with a free amplitude and spectral index reduced the fitted free--free amplitude in M16 and increased the spinning-dust fraction from 28 to 32 per cent. The fraction in M17 remained close to 16 per cent. To constrain the synchrotron contribution in M16, we extended its SED to lower frequencies. At 10, 15, and 20\,arcmin resolution, we repeated the aperture photometry and SED fits with additional measurements from Effelsberg at 1.408\,GHz \citep{Reich1990b} and S-PASS at 2.303\,GHz \citep{Carretti2019}. At the lower angular resolutions, we tested alternative measurements near 1.4\,GHz from CHIPASS \citep{Calabretta2014} and STAPS \citep{Sun2025}. Separate fits included the GLOSTAR single-dish maps at 4.886 and 6.820\,GHz \citep{Gong2026}, restricted to the area of common coverage. At $1^\circ$ resolution, we extended the spectrum down to 408\,MHz using the reprocessed Haslam map \citep{Haslam1982,Remazeilles2015} and an aperture of $1^\circ$ radius. These fits showed no consistent preference for an additional synchrotron component. If the synchrotron emission in this direction is predominantly diffuse, the local background subtraction may have removed much of it. We retained the three-component model for both nebulae.

\subsubsection{Ultracompact \ion{H}{ii} regions}\label{sec:sed-uchii}

Optically thick free--free emission from unresolved ultracompact \ion{H}{ii} regions can contribute to the microwave excess. For M16, \citet[table~3]{planck2013-XV} estimated that such sources could account for at most 3 per cent of their 28.4\,GHz residual. \citet{Poidevin2023} flagged M17 for possible contamination from these sources. To estimate their contribution within our apertures, we cross-matched the NVSS, CORNISH, GLOSTAR and M17 VLA catalogues \citep{Condon1998NVSS,Purcell2013,Yang2023,Yanza2022}, excluding likely extragalactic sources and duplicates. For unclassified sources, we assumed that the free--free emission remains optically thick up to at least 30\,GHz. For a source of fixed angular size, the flux density then rises as $S_\nu\propto\nu^2$. This gives an upper limit to the free--free contribution at 30\,GHz since the spectrum flattens once the gas becomes optically thin. Local CORNISH and VLASS limits further constrained this extrapolation for 19 NVSS sources in M16 \citep{Lacy2020}. We used the measured spectra of M17-UC1 and KW \citep{Johnson1998,Purser2016}. Including the compact \ion{H}{ii} candidates, the selected sources could account for up to 3.48\,Jy (8.2 per cent) of the 30\,GHz excess in M16 and 1.32\,Jy (1.3 per cent) in M17. Applying the infrared colour cuts of \citet{Poidevin2023} to the IRAS catalogue, we found that one source in M17 and none in M16 clearly met both criteria. The classification of IRAS~18174$-$1612 remains uncertain, but the two additional radio sources within its positional error ellipse would contribute only 3.4\,mJy (0.0033 per cent of the M17 excess) at 30\,GHz for $S_\nu\propto\nu^2$.

The shape of the microwave excess provides a second test of the contribution from unresolved \ion{H}{ii} regions, independent of the completeness of the source catalogues. We repeated the SED fits with a compact free--free component in place of spinning dust. Both models included nebular free--free and thermal-dust emission. The additional component had two free parameters, its flux density at 30\,GHz and the turnover frequency at which its optical depth reaches unity. Even with the turnover frequency free to vary between 1 and 300\,GHz, the minimum $\chi^2$ exceeded that of the spinning-dust model by 26.6 in M16 and 8.1 in M17. We then required the compact component to remain optically thick at 30\,GHz ($\tau_{30}\geq1$). The best-fitting compact contribution was negligible in M16, while in M17 the fit deteriorated further and required 22.4\,Jy (22 per cent of the M17 excess) at 30\,GHz, about 17 times the estimated contribution from the catalogued sources. Both the spectral fits and the radio source counts favour spinning dust as the main contributor to the microwave excess in these regions.

\subsection{Spinning-dust emissivities and radiation field strengths}\label{sec:emissivities}

Table~\ref{tab:sed-comparison} shows that our dust temperatures are higher and our emissivity indices generally lower than those reported in previous studies of both nebulae. Our smaller apertures give greater weight to bright nebular emission in the estimates of EM and $\tau_{353}$ and preferentially sample dust close to the stellar clusters and along illuminated cloud surfaces. The larger apertures include a greater contribution from cooler material in the surrounding molecular clouds. Temperature variations within an aperture can broaden the dust spectrum and affect the temperature and emissivity index recovered by a single-temperature fit \citep{Compiegne2011}.

\begin{table}
\centering
\caption{Comparison of the SED models with and without spinning dust. Positive differences favour the model including spinning dust.}
\label{tab:sd-model-comparison}
\small
\setlength{\tabcolsep}{4pt}
\renewcommand{\arraystretch}{1.2}

\begin{tabular*}{\columnwidth}{
    @{\extracolsep{\fill}}lcc@{}
}
\toprule
\toprule
Statistic & M16 & M17 \\
\midrule

$\chi^2_{\rm sd}/{\rm dof}$
& $13.91/17 = 0.82$
& $15.64/17 = 0.92$ \\

$\chi^2_{\rm no\,sd}/{\rm dof}$
& $40.49/20 = 2.02$
& $27.45/20 = 1.37$ \\

$\Delta\chi^2$
& $26.58$
& $11.81$ \\

$\Delta{\rm AIC}$
& $20.58$
& $5.81$ \\

$\Delta{\rm AICc}$
& $15.68$
& $0.91$ \\

$\Delta{\rm BIC}$
& $17.04$
& $2.27$ \\

\addlinespace[0.3em]

$N_{\rm exc}/N_{\rm boot}$
& $0/20\,000$
& $144/20\,000$ \\

$p_{\rm boot}$
& $<1.5\times10^{-4}$
& $7.25\times10^{-3}$ \\

$Z_{\rm boot}\,[\sigma]$
& $>3.62$
& $2.44$ \\

\bottomrule
\end{tabular*}

\smallskip
\begin{minipage}{\columnwidth}
\footnotesize
\textbf{Notes:}
For M16, both AIC and AICc strongly favour the inclusion of spinning dust, while the BIC indicates a very strong preference. For M17, the AIC indicates a moderate preference for spinning dust and the BIC a modest one. The AICc gives comparable support to both models. $N_{\rm exc}$ counts simulations under the no-spinning-dust model with $\Delta\chi^2$ at least as large as observed. For M16, we quote the 95 per cent binomial upper limit on $p_{\rm boot}$. For M17, $p_{\rm boot}=(N_{\rm exc}+1)/(N_{\rm boot}+1)$. $Z_{\rm boot}$ is the equivalent one-sided Gaussian significance.
\end{minipage}
\end{table}
\begin{table*}
\centering
\caption{Comparison of the M16 and M17 SED parameters obtained here and in previous studies. Conversions are described in the notes.}
\label{tab:sed-comparison}
\label{tab:sed-comparison-M16}
\label{tab:sed-comparison-M17}
\footnotesize
\setlength{\tabcolsep}{3pt}
\renewcommand{\arraystretch}{1.25}

\resizebox{\textwidth}{!}{%
\begin{tabular}{@{}lc*{8}{r@{\,}l}cc@{}}
\toprule
\toprule
\multirow{2}{*}{Reference}
& $d_{\rm ap}$
& \multicolumn{2}{c}{$\mathrm{EM}$}
& \multicolumn{2}{c}{$\Delta T_{\rm CMB}$}
& \multicolumn{2}{c}{$A_{\rm sd}$}
& \multicolumn{2}{c}{$\nu_{\rm p,sd}$}
& \multicolumn{2}{c}{\multirow{2}{*}{$W_{\rm sd}$}}
& \multicolumn{2}{c}{$T_{\rm d}$}
& \multicolumn{2}{c}{\multirow{2}{*}{$\beta_{\rm d}$}}
& \multicolumn{2}{c}{$\tau_{353}$}
& \multirow{2}{*}{$A_{\rm sd}/\sigma(A_{\rm sd})$}
& \multirow{2}{*}{$\chi^2/\mathrm{dof}$} \\

& [arcmin]
& \multicolumn{2}{c}{[$10^{3}\,\mathrm{pc\,cm^{-6}}$]}
& \multicolumn{2}{c}{[$\upmu\mathrm{K}_{\rm CMB}$]}
& \multicolumn{2}{c}{[Jy]}
& \multicolumn{2}{c}{[GHz]}
& \multicolumn{2}{c}{}
& \multicolumn{2}{c}{[K]}
& \multicolumn{2}{c}{}
& \multicolumn{2}{c}{[$10^{-4}$]}
&
& \\
\midrule

\multicolumn{20}{@{}l}{\textbf{M16}} \\
\addlinespace[0.3em]

\textit{This work}
& $55.8$
& $6.94$ & ${}^{+0.30}_{-0.31}$
& \multicolumn{2}{c}{--}
& $42.6$ & $\mathord{\pm}8.7$
& $28.8$ & ${}^{+1.7}_{-2.0}$
& $0.44$ & $\mathord{\pm}0.08$
& $29.8$ & ${}^{+1.1}_{-1.0}$
& $1.50$ & $\mathord{\pm}0.05$
& $1.19$ & ${}^{+0.07}_{-0.06}$
& $4.9$
& $0.82$ \\

(1)
& $120$
& $2.96$ & $\mathord{\pm}0.09$
& $20$ & $\mathord{\pm}29$
& $56.1$ & $\mathord{\pm}7.2$
& $26.8$ & $\mathord{\pm}1.9$
& $0.58$ & $\mathord{\pm}0.10$
& $22.7$ & $\mathord{\pm}0.6$
& $1.69$ & $\mathord{\pm}0.04$
& $1.94$ & $\mathord{\pm}0.08$
& $7.8$
& $1.0$ \\

(2)
& $120$
& $0.40$ & $\mathord{\pm}0.07$
& $-70$ & $\mathord{\pm}150$
& $92$ & $\mathord{\pm}15$
& $30.3$ & $\mathord{\pm}9.3$
& $1.0$ & $\mathord{\pm}0.5$
& $19.4$ & $\mathord{\pm}0.9$
& $1.89$ & $\mathord{\pm}0.12$
& $1.72$ & $\mathord{\pm}0.42$
& $6.0$
& $0.3$ \\

(3)
& $120$
& $0.87$ & $\mathord{\pm}0.13$
& $80$ & $\mathord{\pm}110$
& $58$ & $\mathord{\pm}18$\textsuperscript{a}
& $35.0$ & $\mathord{\pm}6.2$
& \multicolumn{2}{c}{--}
& $18.2$ & $\mathord{\pm}1.6$
& $2.08$ & $\mathord{\pm}0.18$
& $1.75$ & $\mathord{\pm}0.93$
& $5.3$
& $0.87$ \\

\addlinespace[0.5em]
\multicolumn{20}{@{}l}{\textbf{M17}} \\
\addlinespace[0.3em]

\textit{This work}
& $48.0$
& $45.2$ & $\mathord{\pm}1.3$
& \multicolumn{2}{c}{--}
& $103$ & $\mathord{\pm}34$
& $31.2$ & ${}^{+3.3}_{-2.8}$
& $0.41$ & $\mathord{\pm}0.08$
& $34.6$ & ${}^{+1.8}_{-1.7}$
& $1.61$ & $\mathord{\pm}0.08$
& $1.35$ & $\mathord{\pm}0.08$
& $3.0$
& $0.93$ \\

(1)\textsuperscript{b}
& $120$
& $8.50$ & ${}^{+0.21}_{-0.30}$
& $8$ & $\mathord{\pm}32$
& $64$ & ${}^{+22}_{-16}$
& $24.5$ & ${}^{+3.1}_{-3.8}$
& $0.58$ & ${}^{+0.23}_{-0.18}$
& $23.1$ & $\mathord{\pm}0.7$
& $1.72$ & $\mathord{\pm}0.05$
& $3.04$ & ${}^{+0.16}_{-0.15}$
& $3.4$
& $0.61$ \\

(2)
& $120$
& $7.27$ & $\mathord{\pm}0.06$
& $125$ & ${}^{(\mathrm{PUL})}$
& $57.7$ & $\mathord{\pm}7.2$
& $27.0$ & $\mathord{\pm}6.0$
& $0.6$ & $\mathord{\pm}0.3$
& $23.1$ & $\mathord{\pm}0.5$
& $1.79$ & $\mathord{\pm}0.04$
& $2.16$ & $\mathord{\pm}0.21$
& $8.0^{\dagger}$
& $0.2$ \\

(3)
& $120$
& $7.47$ & $\mathord{\pm}0.51$
& $530$ & $\mathord{\pm}250$
& $60$ & $\mathord{\pm}44$\textsuperscript{a}
& \multicolumn{2}{c}{--}
& \multicolumn{2}{c}{--}
& $20.6$ & $\mathord{\pm}0.5$
& $2.10$ & $\mathord{\pm}0.11$
& $2.26$ & $\mathord{\pm}0.40$
& $1.9$
& $0.22$ \\

\bottomrule
\end{tabular}%
}

\smallskip
\begin{minipage}{\textwidth}
\footnotesize
\textbf{References:} (1) \citet{Cepeda-Arroita2025}. (2) \citet{Poidevin2023}. (3) \citet{planck2013-XV}.
\textbf{Notes:} $d_{\rm ap}$ is the aperture diameter. Our parameter estimates are posterior medians with 16th--84th-percentile uncertainties. Our $\chi^2$ values refer to the samples with the highest posterior density. Table~\ref{tab:sd-model-comparison} gives the minimum $\chi^2$ without the prior terms. For our amplitude-to-uncertainty ratios, $\sigma(A_{\rm sd})$ is half the 16th--84th-percentile interval. Published $\tau_{250}$ values are converted to $\tau_{353}$ using the corresponding $\beta_{\rm d}$. \textsuperscript{(a)}The published 28.4\,GHz AME residual is listed as a proxy for the peak amplitude. The corresponding detection significances retain the published values and are not calculated from these residuals. PUL indicates that the fitted parameter reached its prior upper limit. $^{(\dagger)}$Formal AME significance reported by \citet{Poidevin2023}. The source was reclassified as ``semi-significant'' owing to potential contamination from ultracompact \ion{H}{ii} regions. \textsuperscript{(b)}M17 was not part of the published catalogue of \citet{Cepeda-Arroita2025}. R.~Cepeda-Arroita fitted this source for the present comparison using the same method, data and aperture definitions. Dashes indicate quantities not fitted, unavailable, or not directly comparable.
\end{minipage}
\end{table*}

Table~\ref{tab:sd-emissivity} lists the spinning-dust emissivities of M16 and M17 relative to several tracers of dust emission. Although spinning dust accounts for a smaller fraction of the 30\,GHz flux density in M17, its brightness temperature per unit dust optical depth, $T_{\rm sd,30}/\tau_{353}$, is about three times that of M16. If the dust opacity per H atom is similar in both regions, M17 emits more strongly in spinning dust per unit dust column. Its smaller fractional excess reflects the much brighter free--free continuum.

The higher spinning-dust emissivity in M17 is accompanied by a higher dust temperature, $34.6\,{\rm K}$ compared with $29.8\,{\rm K}$ in M16. A positive correlation between AME emissivity and radiation-field strength has previously been reported by \citet{planck2013-XV}. To quantify the difference in dust heating between the two nebulae, we estimated the strength of the interstellar radiation field relative to that in the solar neighbourhood following \citet{planck2013-XV},
\begin{equation}
    G_0 =
    \left(\frac{T_{\rm d}}{17.5\,{\rm K}}\right)^{4+\beta_{\rm d}},
    \label{eq:g0}
\end{equation}
where $17.5\,{\rm K}$ is the approximate equilibrium temperature of large dust grains exposed to the local interstellar radiation field. We obtained $G_0=18.6$ for M16 and $45.8$ for M17, corresponding to a radiation field about 2.5 times stronger in M17. Since the fitted dust temperatures are particularly sensitive to the measurements near the peak of the thermal-dust spectrum, we repeated the fits omitting each of the four bands between 90 and 160\,$\upmu$m in turn. The resulting values of $G_0({\rm M17})/G_0({\rm M16})$ ranged from 2.4 to 3.1.

The contrast in radiation-field strength is similar to that in spinning-dust emissivity per unit dust optical depth. After dividing $T_{\rm sd,30}/\tau_{353}$ by $G_0$, we obtained an M17/M16 emissivity ratio of $1.13^{+0.58}_{-0.44}$, consistent with unity. We retained the covariance between the fitted dust parameters when calculating this ratio. A related measure of dust heating is the dust radiance, $\mathcal{R}$, which represents the total thermal-dust intensity integrated over frequency. For dust grains in thermal equilibrium, the energy emitted by the grains balances the energy absorbed from the surrounding radiation field. The radiance consequently depends on both the amount of dust and the intensity of the radiation field, scaling as $\tau_{353}G_0$ at fixed $\beta_{\rm d}$. We calculated $\mathcal{R}$ by integrating the fitted modified blackbody over frequency for each posterior sample. M17 has 3.3 times the dust radiance of M16, yet the ratio of $T_{\rm sd,30}/\mathcal{R}$ between M17 and M16 is $0.95^{+0.46}_{-0.37}$. The two nebulae thus have comparable spinning-dust brightness per unit energy radiated by the dust, consistent with the correlation between AME and dust radiance reported by \citet{Hensley2016}.

We found similarly good agreement between the two nebulae when normalizing the spinning-dust brightness by the IRIS 100\,$\upmu$m and stellar-continuum-corrected IRAC 8\,$\upmu$m intensities. These two bands trace different grain populations. The 100\,$\upmu$m intensity depends on the column and equilibrium temperature of the larger grains and has long been used as a tracer of diffuse Galactic microwave emission \citep{Davies2006}. The IRAC 8\,$\upmu$m band contains prominent PAH emission features. Since individual photons heat these small grains, the intensity of their infrared emission depends on the rate at which they absorb photons from the surrounding radiation field \citep{Hensley2016}. This common dependence on illumination could help explain the agreement between the two nebulae when normalizing the microwave excess by either dust radiance or 8\,$\upmu$m intensity.

The largest difference among the infrared-normalized emissivities occurs at 25\,$\upmu$m. The central value of $T_{\rm sd,30}/I_{25}$ is approximately twice as high in M16, indicating relatively stronger 25\,$\upmu$m emission per unit spinning-dust brightness in M17. This band is particularly sensitive to emission from warm dust and stochastically heated grains. Although the uncertainties are large, the direction of the difference agrees with the higher dust temperature and stronger radiation field inferred for M17.

A stronger radiation field changes the charge distribution of small grains and the rates of rotational excitation and damping associated with infrared photon emission \citep{Ali-Hamoud2009}. To isolate the effect of the radiation field, we used \texttt{SpyDust} to calculate the spinning-dust spectrum of the same grain population exposed to the radiation fields inferred for M16 and M17. We adopted the cold neutral medium conditions of \citet{Ali-Hamoud2009}, keeping the gas density, gas temperature, ionization fractions and grain properties fixed, and varied only the radiation-field strength, setting $\chi=G_0$ for each nebula. The model predicts a 40 per cent increase in the spinning-dust emissivity per H atom at 30\,GHz from M16 to M17. For a common dust opacity per H atom, this corresponds to an emissivity ratio of 1.4, compared with the observed median of 2.8. The stronger radiation field in M17 accounts for part of the observed enhancement in this model. The remaining difference may reflect variations in the physical conditions of the gas or in the abundance and properties of the small grains responsible for the microwave emission \citep{Ysard2011,Hensley2016}.

\begin{table}
\centering
\caption{Spinning-dust emissivities, radiation field strengths, and dust radiances for M16 and M17.}
\label{tab:sd-emissivity}
\small
\setlength{\tabcolsep}{2pt}
\renewcommand{\arraystretch}{1.3}

\begin{tabular*}{\columnwidth}{
    @{\extracolsep{\fill}}
    l
    c
    r@{\extracolsep{0pt}\,}l
    @{\extracolsep{\fill}}
    r@{\extracolsep{0pt}\,}l
    @{}
}
\toprule
\toprule
Quantity & Unit
& \multicolumn{2}{c}{M16}
& \multicolumn{2}{c@{}}{M17} \\
\midrule

$T_{\rm sd,30}/\tau_{353}$
& K
& $62$  & ${}^{+14}_{-13}$
& $174$ & ${}^{+63}_{-62}$ \\

$T_{\rm sd,30}/(\tau_{353}G_0)$
& K
& $3.30$ & ${}^{+0.76}_{-0.69}$
& $3.7$  & ${}^{+1.5}_{-1.3}$ \\

$T_{\rm sd,30}/\mathcal{R}$
& $\upmu{\rm K}\,(\upmu{\rm W\,m^{-2}\,sr^{-1}})^{-1}$
& $225$ & ${}^{+50}_{-48}$
& $215$ & ${}^{+78}_{-78}$ \\

$T_{\rm sd,30}/I_{100\,\upmu{\rm m}}$
& $\upmu{\rm K}\,({\rm MJy\,sr^{-1}})^{-1}$
& $8.6$  & ${}^{+2.3}_{-2.0}$
& $10.0$ & ${}^{+4.0}_{-3.6}$ \\

$T_{\rm sd,30}/I_{8\,\upmu{\rm m},{\rm dust}}$
& $\upmu{\rm K}\,({\rm MJy\,sr^{-1}})^{-1}$
& $313$ & ${}^{+88}_{-74}$
& $310$ & ${}^{+120}_{-110}$ \\

$T_{\rm sd,30}/I_{25\,\upmu{\rm m}}^{\rm IRIS}$
& $\upmu{\rm K}\,({\rm MJy\,sr^{-1}})^{-1}$
& $66$ & ${}^{+19}_{-16}$
& $32$ & ${}^{+13}_{-12}$ \\

$G_0$
& ---
& $18.6$ & ${}^{+3.5}_{-3.0}$
& $45.8$ & ${}^{+12.5}_{-9.8}$ \\

$\mathcal{R}$
& $\upmu{\rm W\,m^{-2}\,sr^{-1}}$
& $32.4$  & ${}^{+2.5}_{-2.3}$
& $108.0$ & ${}^{+10.7}_{-9.7}$ \\

\bottomrule
\end{tabular*}
\end{table}

\section{Spatial template fitting of the diffuse emission}\label{sec:template-fitting}

\begin{figure*}
    \centering
    \includegraphics[width=0.9\textwidth]{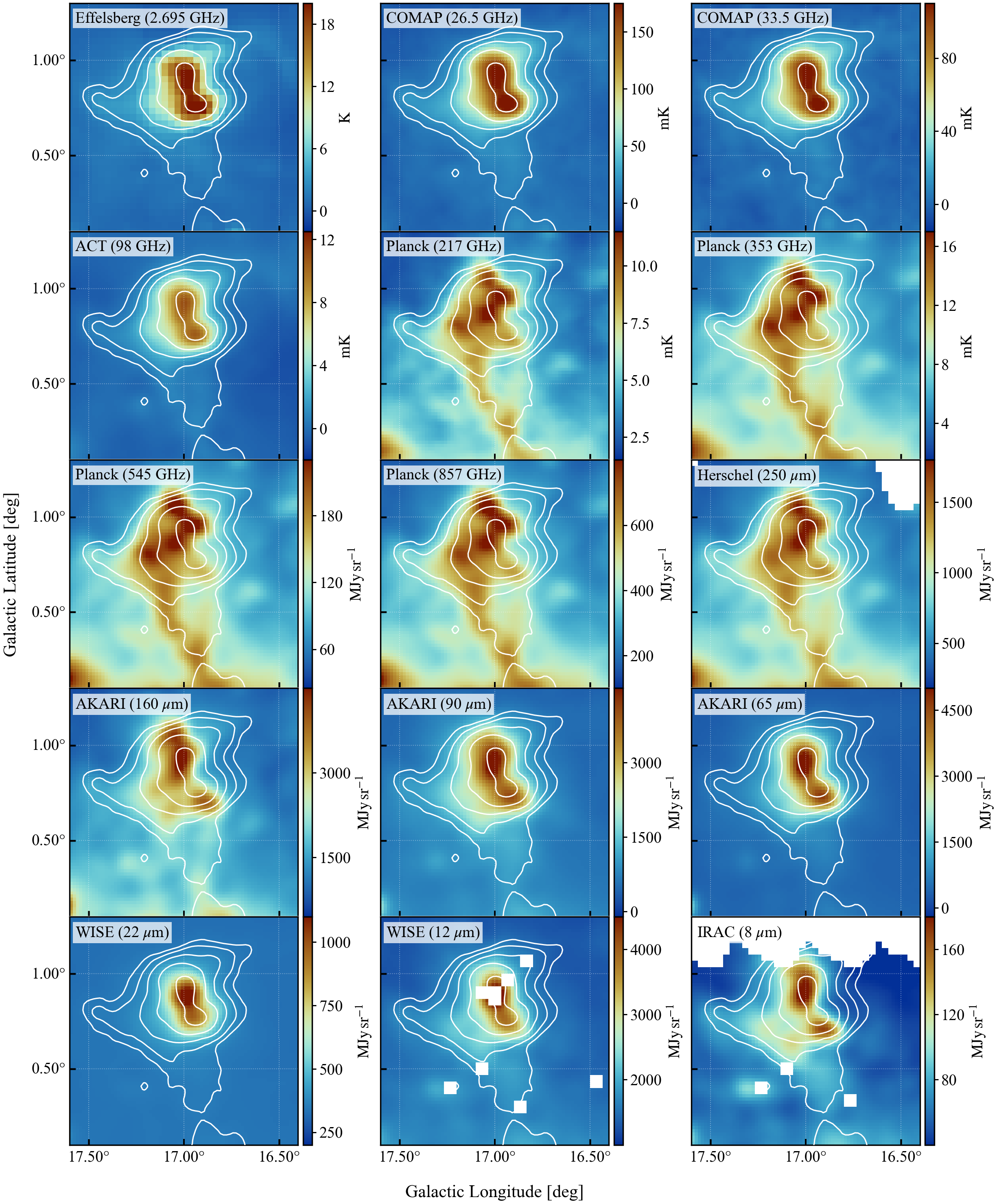}
    \caption{Multiwavelength maps of M16 at a common angular resolution of 5\,arcmin. The frequency or wavelength is indicated in each panel. White contours show the COMAP 26.5\,GHz emission at 10, 20, 40, 80, and 160\,mK.}
    \label{fig:m16-multifrequency}
\end{figure*}

The aperture SEDs show a spinning-dust contribution in both nebulae, superposed on a stronger free--free component at COMAP frequencies. Figure~\ref{fig:m16-multifrequency} compares the spatial distribution of the radio and infrared emission in M16 at a common angular resolution. The Effelsberg and COMAP maps show similar structures, with the brightest emission concentrated in the northern part of the nebula and fainter emission extending southward. The relative brightness of these structures changes across the infrared bands. The \textit{Planck} and \textit{Herschel} maps show substantial extended emission south of the bright radio peaks, while the bright central region is more prominent in the shorter-wavelength AKARI and WISE maps. The IRAC 8\,$\upmu$m map shows structure surrounding and extending beyond the strongest radio emission. To identify which infrared map best traces the diffuse microwave emission around M16 and M17, we excluded the brightest nebular emission and fitted the radio, dust, and large-scale background templates simultaneously to the COMAP maps.

\subsection{Diffuse-field model and fitting region}\label{sec:template-method}

\begin{figure}
    \centering
    \includegraphics[width=\columnwidth]{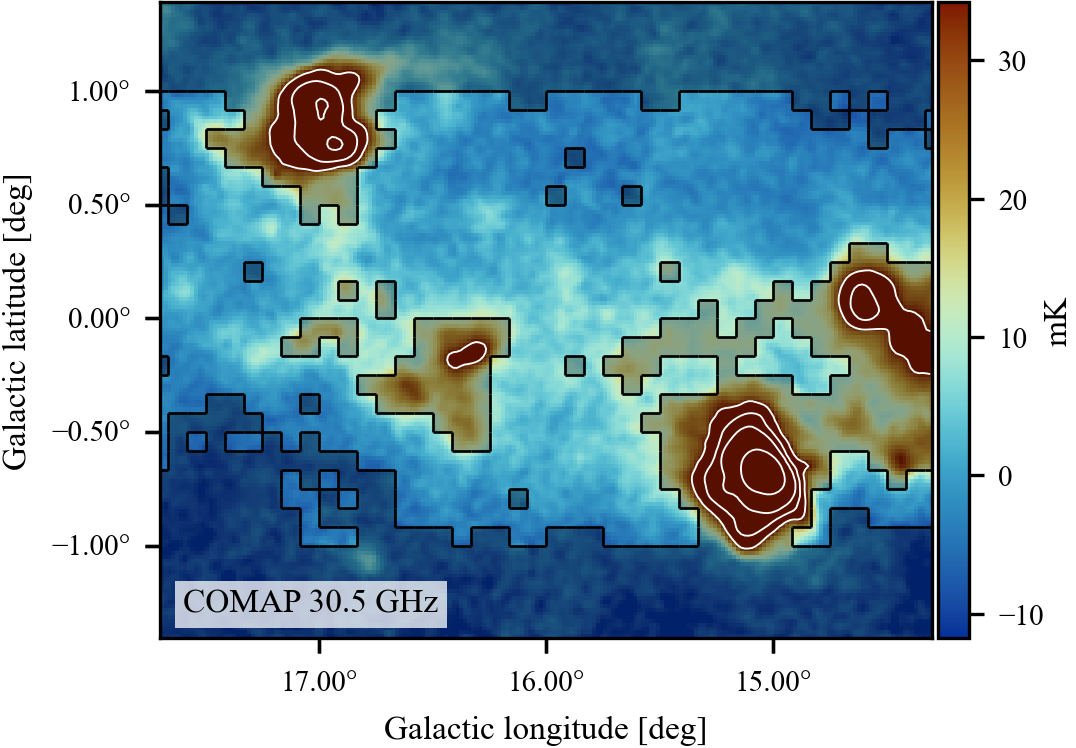}
    \caption{COMAP 30.5\,GHz emission at 5\,arcmin resolution. Dark shading marks pixels excluded from the common diffuse-field fit, with the mask boundaries shown in black.}
    \label{fig:template-mask}
\end{figure}

Our field measures $3.5$ degrees across and is centred at $(\ell,b)=(16^\circ,0^\circ)$. The maps share an effective resolution of 5\,arcmin FWHM and a grid of square 5\,arcmin pixels. For the template fits, we adopted a coarser pixel grid than for aperture photometry to limit oversampling in the regressions. We selected the fitting region from the inverse-variance-weighted mean of the eight COMAP bands, retaining pixels between the 30th and 85th brightness percentiles and removing the outer latitude rows. This selection excludes the bright nebular cores and the faintest parts of the field. We further required valid measurements in all eight COMAP bands and all radio and dust templates, together with finite, positive COMAP uncertainties. The resulting mask contains 651 pixels, common to all template fits and model comparisons. Figure~\ref{fig:template-mask} shows the fitting region overlaid on the COMAP 30.5\,GHz map. For this illustration, the continuum map is smoothed to 5\,arcmin and retains its native pixel sampling. The mask is displayed on the 5\,arcmin analysis grid, without smoothing or interpolation. Shaded pixels are excluded from the fits.

For each combination of one radio and one dust template, we modelled the COMAP brightness-temperature vector at frequency $\nu$ as
\begin{equation}
    \mathbfit{d}_\nu =
    a_{\rm ff,\nu}\mathbfit{t}_{\rm ff,\nu}
    + a_{{\rm d},\nu}\mathbfit{t}_{\rm d}
    + \mathbfss{P}\mathbfit{c}_\nu
    + \mathbfit{n}_\nu,
    \label{eq:template-model}
\end{equation}
where $\mathbfit{d}_\nu$ contains the COMAP measurements in the selected pixels, $\mathbfit{t}_{\rm ff,\nu}$ and $\mathbfit{t}_{\rm d}$ are the radio and dust templates, and $\mathbfit{n}_\nu$ represents the noise. The radio amplitude $a_{\rm ff,\nu}$ is dimensionless, while $a_{{\rm d},\nu}$ has units of K$_{\rm RJ}$ per unit of the dust template. For the radio component, we compared the Effelsberg 2.695\,GHz, Parkes 4.85\,GHz and Nobeyama 10.3\,GHz maps as free--free tracers and included the ACT--\textit{Planck} 98\,GHz map as a continuum control. The 19 dust templates comprise the \textit{Planck}, IRIS, AKARI, WISE, MIPS and IRAC bands listed in Table~\ref{tab:ancillary}, including the stellar-continuum-corrected IRAC 8\,$\upmu$m map defined in equation~\ref{eq:irac-dust}. Several of these radio and infrared maps share large-scale variations in brightness along the Galactic plane. To account for this structure, we considered eight background models, represented by the columns of $\mathbfss{P}$ with coefficients $\mathbfit{c}_\nu$. All models include a constant offset, to which we added a linear gradient in Galactic longitude, Galactic latitude, both coordinates, or neither. We repeated these four fits with an additional cosecant-latitude term to describe the increase in brightness towards the Galactic plane. This term is proportional to $\csc[\max(|b|,0.25^\circ)]$, where the lower limit avoids the divergence at $b=0^\circ$.

For each COMAP band, we extrapolated the radio templates from their respective reference frequencies $\nu_0$ using
\begin{equation}
    \mathbfit{t}_{\rm ff,\nu} =
    \mathbfit{t}_{{\rm ff},0}
    \left(\frac{\nu}{\nu_0}\right)^{-2.12},
    \label{eq:template-ff}
\end{equation}
where $-2.12$ is the adopted free--free spectral index in Rayleigh--Jeans brightness temperature. We considered two treatments of the free--free emission. In the first, we fitted $a_{\rm ff,\nu}$ independently in each COMAP band, together with the dust and background amplitudes. In the second, we fixed $a_{\rm ff,\nu}=1$ and subtracted the extrapolated radio map from the COMAP data before fitting the dust and background terms. The second approach is particularly useful in regions where the radio and infrared emission share similar spatial structures, since the amount of free--free emission subtracted is independent of the choice of dust template. For positive fitted radio amplitudes, we calculated the equivalent spectral index between the reference frequency and each COMAP band,

\begin{equation}
    \beta_{\rm eq,\nu} =
    -2.12+\frac{\ln a_{\rm ff,\nu}}{\ln(\nu/\nu_0)}.
    \label{eq:template-beta}
\end{equation}
Differences in calibration and spatial filtering between surveys, as well as additional emission present in the radio templates, can affect the inferred spectral indices.

We determined the template coefficients by weighted linear least squares. Let $\mathbfss{A}_\nu$ denote the matrix of fitted templates and $\mathbfss{N}_\nu$ the diagonal noise covariance matrix constructed from the COMAP rms map. The solution is
\begin{equation}
    \hat{\mathbfit{a}}_\nu =
    (\mathbfss{A}_\nu^{\rm T}\mathbfss{N}_\nu^{-1}\mathbfss{A}_\nu)^{-1}
    \mathbfss{A}_\nu^{\rm T}\mathbfss{N}_\nu^{-1}\mathbfit{d}_\nu,
    \label{eq:template-solution}
\end{equation}
where $\hat{\mathbfit{a}}_\nu$ contains the fitted template and background amplitudes. For the fixed-amplitude fits, $\mathbfit{d}_\nu$ in equation~\ref{eq:template-solution} is replaced by $\mathbfit{d}_\nu-\mathbfit{t}_{\rm ff,\nu}$. We propagated the native COMAP rms through smoothing and reprojection. The coefficient uncertainties include the formal fit errors, the 5 per cent COMAP calibration uncertainty and the adopted calibration uncertainties of the fitted templates. Calibration terms were excluded from the pixel weights and the calculation of $\chi^2$.

The initial search combined 19 dust templates, four radio templates, eight background models and two free--free amplitude prescriptions. We fitted each of the 1\,216 configurations independently to the eight COMAP bands, giving a total of 9\,728 fits. To quantify the contribution of the dust templates, we repeated the fits without the dust term in equation~\ref{eq:template-model}. In this case, the radio template and the large-scale background alone describe the COMAP emission. We compared these fits with those obtained after introducing each of the 19 dust templates on the same 651 pixels.

For model selection, we calculated $\mathrm{BIC}_\nu=\chi^2_\nu+k_\nu\ln N_\nu$ in each COMAP band, where $k_\nu$ is the number of fitted coefficients and $N_\nu$ is the number of fitted pixels. Table~\ref{tab:template-chi2} reports the mean $\Delta\mathrm{BIC}$ across the eight bands relative to the corrected IRAC 8\,$\upmu$m map for each free--free prescription. We used the same four background terms throughout this comparison and selected the radio template that minimized the summed $\chi^2$ across the eight bands for each dust tracer. Averaging the BIC differences preserves the ranking and gives the typical improvement per band. The calculation neglects correlations between neighbouring pixels and between COMAP bands.

Finally, we examined the influence of individual structures within the fitting region on the dust coefficients and the relative ranking of the infrared templates. We divided the field into 20\,arcmin squares and repeated the fits after excluding each occupied square in turn. For the comparison between the original and stellar-continuum-corrected IRAC 8\,$\upmu$m maps, we carried out a spatial bootstrap using blocks of 15, 20 and 30\,arcmin on a side. For each block size, we generated 5000 realizations by sampling the occupied blocks with replacement, using the same selection of blocks for both templates and all eight COMAP bands. We retained the Parkes radio template and the four background terms used in Table~\ref{tab:template-chi2} throughout this test.

\subsection{Preferred diffuse-field tracer}\label{sec:template-field-results}

The Parkes 4.85\,GHz map gives the lowest summed $\chi^2$ across the eight COMAP bands for all 19 dust templates and for the model without dust, irrespective of the free--free prescription. For both IRAC 8\,$\upmu$m templates, the preferred background consists of a constant and linear gradients in Galactic longitude and latitude when the free--free amplitude is fitted. Fixing the amplitude favours the inclusion of a cosecant-latitude term. We retained all four background terms in Table~\ref{tab:template-chi2} so that the two free--free prescriptions could be compared directly.

Table~\ref{tab:template-chi2} shows that the stellar-continuum-corrected IRAC 8\,$\upmu$m map gives the best fit to the diffuse COMAP emission. Including this template reduces $\chi^2_{\rm red}$ from 2.22 to 1.56 when the free--free amplitude is fitted and from 2.23 to 1.79 when it is fixed. The corrected map ranks first in all eight COMAP bands under both prescriptions, followed by the original IRAC 8\,$\upmu$m map. Among the remaining tracers, MIPS 24\,$\upmu$m gives the best overall fit when the free--free amplitude is fitted, while the \textit{Planck} submillimetre maps perform better when it is fixed. As a consistency check on our choice of angular resolution and pixel size, we repeated the template fits after smoothing the maps to 10\,arcmin resolution and reprojecting them onto a grid with 10\,arcmin pixels. The corrected IRAC 8\,$\upmu$m map remained the preferred dust template in both cases.

\begin{table}
\centering
\caption{Dust-template comparison across the eight COMAP bands.}
\label{tab:template-chi2}
\footnotesize
\setlength{\tabcolsep}{2pt}
\renewcommand{\arraystretch}{1.15}

\begin{tabular*}{\columnwidth}{@{\extracolsep{\fill}}lrrrr@{}}
\toprule
\toprule
& \multicolumn{4}{c}{Free--free amplitude} \\
\cmidrule(lr){2-5}
& \multicolumn{2}{c}{Fitted}
& \multicolumn{2}{c}{Fixed} \\
\cmidrule(lr){2-3}\cmidrule(lr){4-5}
Dust template & $\chi^2_{\rm red}$ & $\overline{\Delta{\rm BIC}}$ & $\chi^2_{\rm red}$ & $\overline{\Delta{\rm BIC}}$ \\
\midrule
IRAC 8\,$\upmu$m dust & 1.56 & 0.0 & 1.79 & 0.0 \\
IRAC 8\,$\upmu$m & 1.59 & 17.3 & 1.81 & 9.6 \\
MIPS 24\,$\upmu$m & 1.85 & 189.1 & 2.05 & 165.1 \\
AKARI 90\,$\upmu$m & 1.87 & 199.7 & 2.05 & 161.9 \\
WISE 12\,$\upmu$m & 1.89 & 212.6 & 2.04 & 159.5 \\
\textit{Planck} 857\,GHz & 1.92 & 232.6 & 1.98 & 120.5 \\
IRIS 100\,$\upmu$m & 1.92 & 234.3 & 2.07 & 174.7 \\
\textit{Planck} 353\,GHz & 1.93 & 240.6 & 1.99 & 125.8 \\
\textit{Planck} 545\,GHz & 1.94 & 242.4 & 1.99 & 127.0 \\
AKARI 65\,$\upmu$m & 2.04 & 308.6 & 2.13 & 219.5 \\
AKARI 140\,$\upmu$m & 2.08 & 334.8 & 2.12 & 211.2 \\
AKARI 160\,$\upmu$m & 2.08 & 338.3 & 2.12 & 211.2 \\
WISE 3.4\,$\upmu$m & 2.11 & 352.1 & 2.12 & 210.2 \\
IRIS 60\,$\upmu$m & 2.14 & 372.0 & 2.19 & 257.6 \\
WISE 22\,$\upmu$m & 2.16 & 390.2 & 2.22 & 272.0 \\
IRIS 25\,$\upmu$m & 2.17 & 393.4 & 2.20 & 260.4 \\
IRAC 3.6\,$\upmu$m & 2.20 & 412.2 & 2.21 & 267.1 \\
WISE 4.6\,$\upmu$m & 2.21 & 421.8 & 2.22 & 274.0 \\
IRIS 12\,$\upmu$m & 2.22 & 427.0 & 2.23 & 282.6 \\
\midrule
No dust template & 2.22 & 423.6 & 2.23 & 277.2 \\
\bottomrule
\end{tabular*}

\smallskip
\begin{minipage}{\columnwidth}
\footnotesize
\textbf{Notes:} $\chi^2_{\rm red}=\sum_\nu\chi^2_\nu/\sum_\nu{\rm dof}_\nu$. $\overline{\Delta{\rm BIC}}$ is the mean difference per band relative to the corrected IRAC 8\,$\upmu$m map within each prescription. Positive values favour the corrected map. Minimizing the summed $\chi^2$ selects Parkes in every case. The fixed prescription adopts $\beta_{\rm ff}=-2.12$ and unit normalization. These statistics neglect correlations between pixels and between bands.
\end{minipage}
\end{table}

Subtracting the stellar continuum from the IRAC 8\,$\upmu$m map improved the fit under both free--free prescriptions. The two IRAC templates have the same number of fitted parameters, so their difference in BIC comes entirely from the reduction in $\chi^2$. The preference for the corrected map was very strong when we fitted the free--free amplitude ($\overline{\Delta{\rm BIC}}=17.3$) and strong when we fixed it ($\overline{\Delta{\rm BIC}}=9.6$). In the spatial bootstrap described in Section~\ref{sec:template-method}, the corrected map gave a lower mean BIC in at least 98.86 per cent of the realizations for every block size and both free--free prescriptions.

Increasing the stellar-continuum subtraction coefficient in equation~\ref{eq:irac-dust} from 0.15 to 0.30 progressively reduced $\chi^2$, with the best fit at the upper end of the range tested. Although the COMAP data favour a larger subtraction, we retained the value of 0.232 adopted from \citet{Helou2004} to keep the construction of the infrared template independent of the microwave data.

\begin{figure*}
    \centering
    \includegraphics[width=\textwidth]{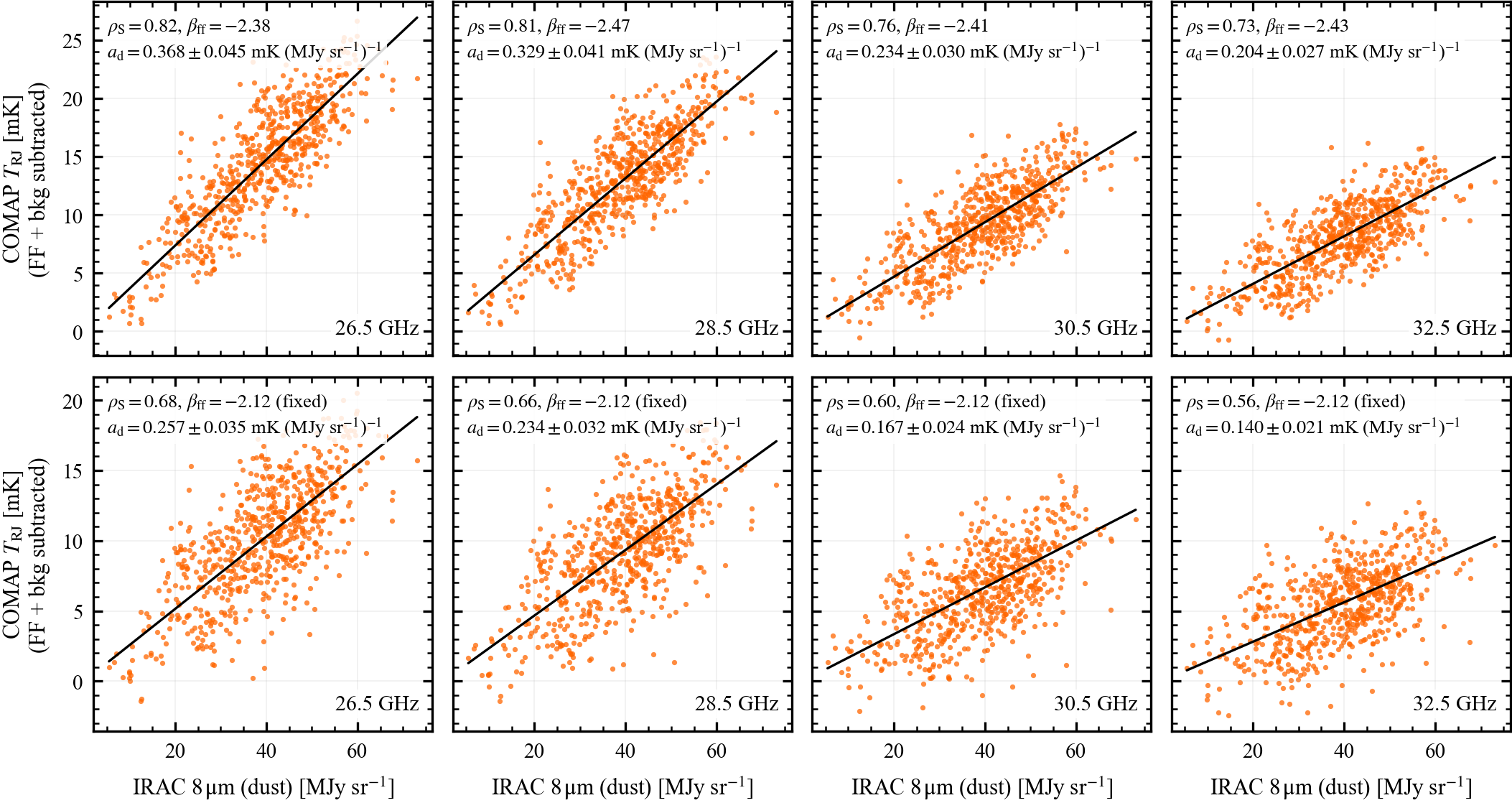}
    \caption{COMAP brightness temperature after subtraction of the free--free and background components versus stellar-continuum-corrected IRAC 8\,$\upmu$m intensity. The upper and lower rows show the results for fitted and fixed free--free amplitudes, respectively. The lines show the fitted dust contributions. All four panels within each row share the same axis limits.}
    \label{fig:template-tt}
\end{figure*}

Figure~\ref{fig:template-tt} shows the correlation between the corrected IRAC 8\,$\upmu$m intensity and the COMAP brightness temperature remaining after subtraction of the Parkes free--free and background components. We used the same pixels as in Table~\ref{tab:template-chi2}, adopting the preferred background model for each free--free prescription. The Spearman correlation coefficients range from 0.73 to 0.82 across the four bands shown when the free--free amplitude is fitted. Fixing the amplitude increases the scatter, particularly at the higher frequencies, although the correlation remains apparent, with coefficients ranging from 0.56 to 0.68.

Some degree of spatial correlation between the radio and infrared templates is expected, as both trace emission associated with the star-forming regions. This complicates the separation of their contributions to the COMAP maps. After removing the four background terms used in Table~\ref{tab:template-chi2}, we found weighted correlations of 0.48--0.50 between the Parkes and corrected IRAC maps across the eight bands. We then omitted each of the 68 occupied 20\,arcmin squares in turn and refitted both amplitudes. The dust coefficient changed by at most 5.2 per cent.

The slope in Fig.~\ref{fig:template-tt} decreases with frequency. Between 26.5 and 32.5\,GHz, the fitted microwave brightness temperature per unit infrared intensity falls from $0.368\pm0.045$ to $0.204\pm0.027$\,mK\,(MJy\,sr$^{-1}$)$^{-1}$ when the free--free amplitude is fitted and from $0.257\pm0.035$ to $0.140\pm0.021$\,mK\,(MJy\,sr$^{-1}$)$^{-1}$ when it is fixed. The fractional decrease is about 45 per cent in both cases. For comparison, optically thin free--free emission with $T_{\rm ff}\propto\nu^{-2.12}$ decreases by 35 per cent over the same frequency interval. To reproduce the observed decline from a signal with this spectral index through calibration errors alone, the relative COMAP response at 32.5\,GHz would have to be 15--16 per cent lower than at 26.5\,GHz.

In the aperture fits, the Rayleigh--Jeans brightness temperature of spinning dust decreases by 35 per cent in M16 and 28 per cent in M17 between 26.5 and 32.5\,GHz. The diffuse emission appears to have a steeper spectrum over the COMAP band. We compared the distributions of fractional decreases from the spatial block bootstrap with those from the aperture SED posteriors. The 95 per cent intervals for the difference include zero for both nebulae at all three block sizes and under both free--free prescriptions. The evidence for a difference in spectral shape between the diffuse and nebular emission is therefore tentative.

\begin{figure*}
    \centering
    \includegraphics[width=0.9\textwidth]{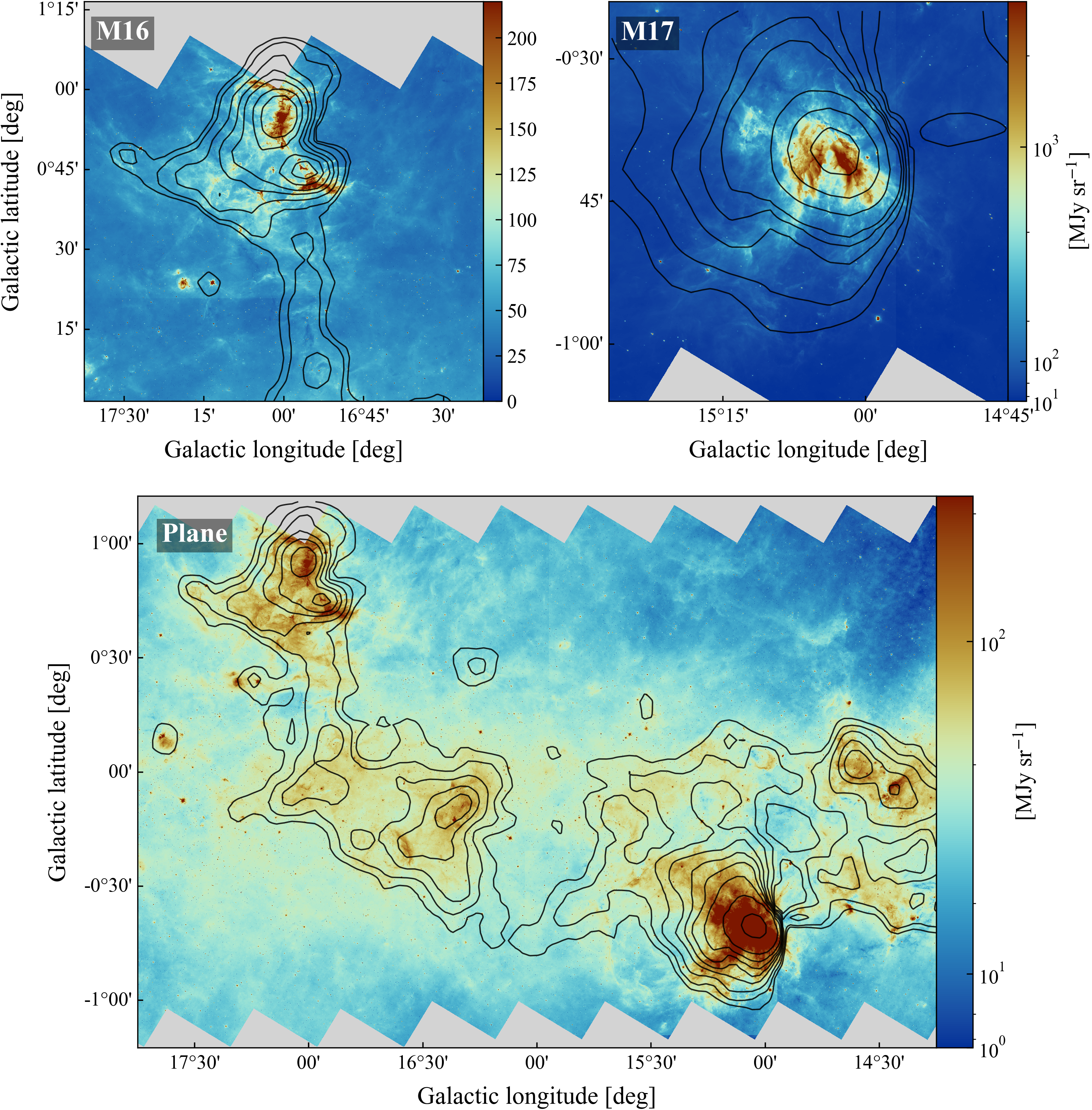}
    \caption{IRAC 8\,$\upmu$m emission in M16, M17, and the full field after subtraction of the stellar continuum. Black contours show the COMAP 30.5\,GHz brightness at 6\,arcmin resolution remaining after subtraction of the free--free and geometrical-background components. The free--free estimate uses the Effelsberg 2.695\,GHz map with $\beta_{\rm ff}=-2.12$. The contours retain the dust-correlated microwave emission.}
    \label{fig:template-contours}
\end{figure*}

Figure~\ref{fig:template-contours} compares the stellar-continuum-corrected IRAC 8\,$\upmu$m intensity with the COMAP 30.5\,GHz brightness remaining after subtraction of the free--free and geometrical-background components. For this comparison, we estimated the free--free emission independently from the Effelsberg 2.695\,GHz map, assuming $\beta_{\rm ff}=-2.12$. In M16, the contours follow the extended infrared emission and its principal brightness enhancements, while in M17 they surround the bright infrared complex and extend into the neighbouring material. Subtracting the free--free and background terms fitted to the diffuse field recovers much of the infrared morphology even in the bright regions we excluded from the template fits.

The IRAC 8\,$\upmu$m band contains the prominent 7.7 and 8.6\,$\upmu$m PAH features, and previous infrared observations have identified PAH-emitting PDRs around both M16 and M17 \citep{Povich2007,Flagey2011}. The spatial correspondence in Fig.~\ref{fig:template-contours}, together with the aperture SEDs, supports an association between spinning-dust emission and the PAH-bright material surrounding the ionized gas. For grains heated by individual photons, however, the infrared power emitted per grain increases with the intensity of the radiation field \citep{Hensley2016}. Part of the observed correlation may therefore arise from variations in illumination. Other populations of very small grains mixed with the PAHs could contribute to the microwave emission.

SPHEREx observations of the 3.3\,$\upmu$m PAH feature offer a more direct comparison with the microwave emission \citep{Bock2026,Hora2026,Cepeda-Arroita2026}. Unlike the broadband IRAC measurements, the SPHEREx spectra sample both the PAH feature and its adjacent continuum. \citet{saydjari2026} have used these measurements to map PAH emission in several fields, including the Rosette Nebula and M31. A comparison of the 3.3\,$\upmu$m feature with the COMAP emission across M16 and M17, accounting for spatial variations in the radiation field, would help establish how closely the spinning-dust emissivity follows the PAH emission. We leave this analysis to future work.

\section{Radio recombination lines}\label{sec:rrl}

The COMAP frequency band contains five hydrogen H$n\alpha$ transitions with $n=58$--62, seven H$n\beta$ transitions with $n=72$--78, and eight H$n\gamma$ transitions with $n=82$--89. These lines arise from transitions between highly excited atomic levels following recombination. In this notation, H identifies hydrogen, $n$ is the principal quantum number of the lower level, and $\alpha$, $\beta$, and $\gamma$ denote transitions from $n+1$, $n+2$, and $n+3$ to $n$, respectively. RRLs trace the ionized gas even where dust obscures the optical emission. We used the H$n\beta$/H$n\alpha$ ratio to test the optically thin LTE prediction and compared H$n\alpha$ with the radio continuum to estimate the electron temperature. This analysis covers only the recovered nebular emission. We did not use the RRL maps as free--free templates across the full field.

\subsection{RRL processing, maps, and line profiles}\label{sec:rrl-spectra}\label{sec:rrl-moments}

\citet{Rennie2022} mapped the ionized gas in W43 by stacking the five H$n\alpha$ transitions in the COMAP band. To improve the signal-to-noise ratio of the weak lines in M16 and M17, we formed separate stacks for H$n\alpha$, H$n\beta$ and H$n\gamma$. The five survey pointings span $14.46^\circ\leq\ell\leq17.66^\circ$. Three cover each nebula, with one common to both. After gain calibration (Section~\ref{sec:comap}), we retained the individual 2\,MHz channels and processed each feed and sideband separately. In each channel, we fitted the atmospheric emission as a function of air mass and the ground pickup as a function of azimuth. We typically rejected 15--20 per cent of the scans because of high system temperatures or strong time-correlated noise.

We adapted the principal component analysis (PCA) procedure of \citet{Lunde2024} to identify fluctuations common to several frequency channels in each scan. To preserve extended line emission, we omitted the high-pass filter used during normalization. Only the first PCA mode, which accounts for the largest fraction of the variance, exceeded the threshold set by simulated white-noise scans. In the three pointings covering M17, H$n\alpha$ was bright enough to contribute to this mode, so we omitted the PCA step for this line. We removed the first mode from H$n\alpha$ in the other two pointings and from H$n\beta$ and H$n\gamma$ in all five. Both weaker lines were below the noise level in individual scans. At each time sample, we fitted and subtracted a polynomial baseline over a window extending 100 channels on either side of each rest frequency. The baseline fit excluded 15 channels on either side of the line. For H$n\alpha$ in the M17 pointings, we extended the mask to 25 channels on each side to exclude the neighbouring helium line.

\begin{figure}
    \centering
    \includegraphics[width=\columnwidth]{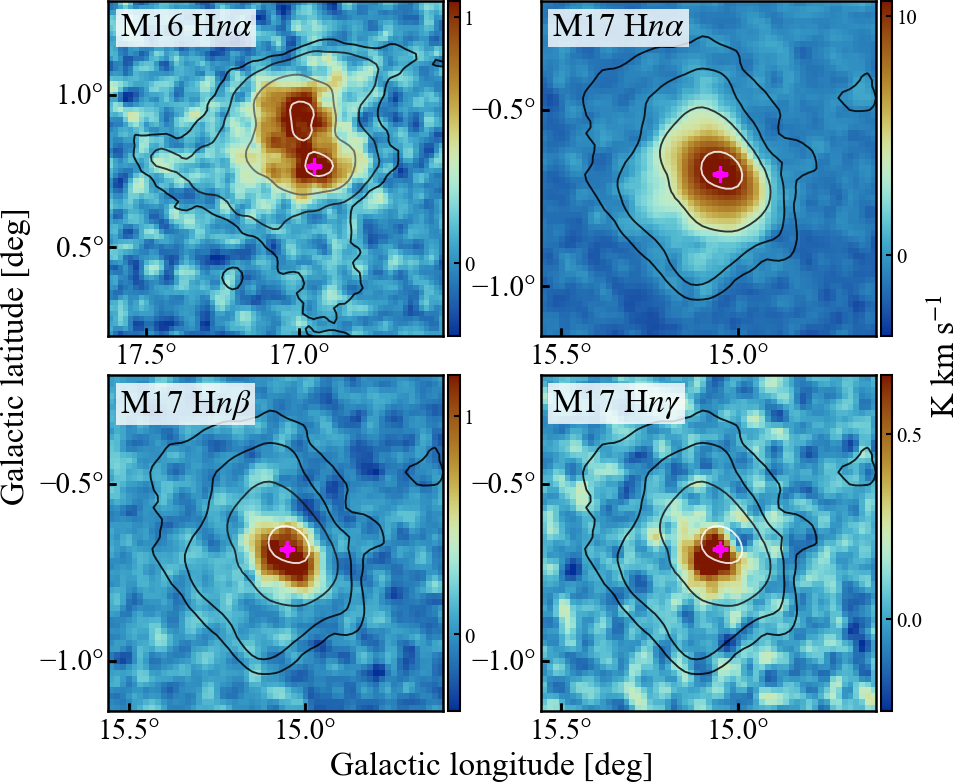}
    \caption{Velocity-integrated RRL maps at 5\,arcmin resolution. Panels show M16 H$n\alpha$, M17 H$n\alpha$, H$n\beta$, and H$n\gamma$, from top left to bottom right. Contours trace the matched-resolution COMAP 30.5\,GHz continuum at the 65th, 80th, 92nd, and 99th percentiles of valid pixels within each displayed field. Magenta crosses mark the H$n\alpha$ moment-zero peaks used to extract the spectra in Fig.~\ref{fig:rrl-profiles}.}
    \label{fig:rrl-moment0}
\end{figure}

\begin{figure}
    \centering
    \includegraphics[width=\columnwidth]{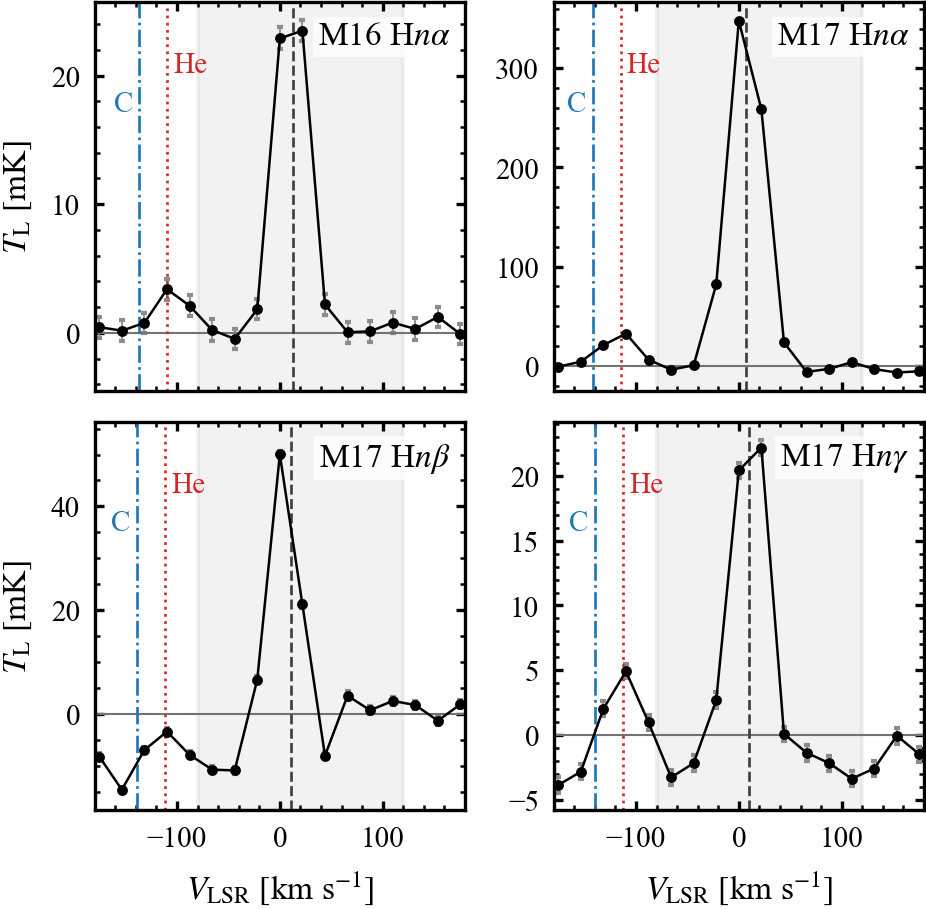}
    \caption{Stacked RRL profiles at the positions marked in Fig.~\ref{fig:rrl-moment0}, with the same panel order. Points show baseline-subtracted brightness temperatures with propagated uncertainties. Dotted and dash-dotted lines mark the expected helium and carbon positions, respectively. Shading indicates the $-80$ to $+120$\,km\,s$^{-1}$ integration window.}
    \label{fig:rrl-profiles}
\end{figure}

We aligned the transitions in velocity after correcting each scan to the local standard of rest (LSR), with an estimated accuracy of $\pm0.5$\,km\,s$^{-1}$. For each line family, we combined the spectra into a single cube using inverse-variance weights. At each sky pixel and velocity $v$, the stacked brightness temperature for family $X$ is
\begin{equation}
    T_{L,X}(v)=
    \frac{\sum_i w_i T_{L,i,X}(v)}
         {\sum_i w_i},
    \qquad w_i=\sigma_i^{-2},
    \label{eq:rrl-stack}
\end{equation}
where $X$ denotes $\alpha$, $\beta$ or $\gamma$. Each measurement $i$ contributes a continuum-subtracted Rayleigh--Jeans brightness temperature $T_{L,i,X}$ in kelvin, with white-noise uncertainty $\sigma_i$ and weight $w_i$. The accepted transitions can differ between pointings, and the weights vary with position and velocity. On a fixed Galactic grid of square 1\,arcmin pixels, we smoothed each channel from the native 4.5\,arcmin beam to 5\,arcmin for the maps in Fig.~\ref{fig:rrl-moment0} and to 6\,arcmin for the profiles in Fig.~\ref{fig:rrl-profiles}. We propagated the white noise in each channel through the stack. For Gaussian smoothing, we summed the pixel variances multiplied by the squared kernel weights. The noise estimate assumes independent pixel noise and excludes residual baseline structure and calibration uncertainty.

With a channel spacing of about 22\,km\,s$^{-1}$, the measured peak depends on where the line centre falls within a channel. We therefore compared the velocity-integrated brightnesses. For each stack, we integrated over the nine channels with centres between $-80$ and $+120$\,km\,s$^{-1}$ using the trapezoidal rule,
\begin{equation}
    W_X=\sum_{k\in\mathcal{V}}q_k T_{L,X}(v_k),
    \label{eq:rrl-moment0}
\end{equation}
where $W_X$ is in K\,km\,s$^{-1}$ and $v_k$ is the central LSR velocity of channel $k$. The weights $q_k$ equal the channel spacing for the seven interior channels in $\mathcal{V}$ and half the spacing at either end. We required valid data and uncertainties in all nine channels and summed the channel variances weighted by $q_k^2$, assuming independent channel noise. Figure~\ref{fig:rrl-moment0} shows that the line emission follows the continuum and is more extended in M16 than in M17. We extracted the profiles in Fig.~\ref{fig:rrl-profiles} at the peak of the integrated H$n\alpha$ emission in each aperture. H$n\alpha$ is prominent in both nebulae, while H$n\beta$ and H$n\gamma$ are clearly visible only in M17. The M16 H$n\alpha$ profile has a shoulder of uncertain origin on its low-velocity side. In M17, helium emission appears at the expected offset of about $-122$\,km\,s$^{-1}$ from hydrogen. At the native 4.5\,arcmin resolution, the brightness in the channel nearest the helium line was $0.095\pm0.008$ times the peak H$n\alpha$ brightness. The uncertainty includes contributions from channel noise and the baseline fit. The expected helium and carbon lines are only 1.2 channels apart, so we did not use this ratio to infer a helium abundance.

\subsection{LTE tests and electron temperature}\label{sec:rrl-lte}

\begin{figure*}
    \centering
    \includegraphics[width=\textwidth]{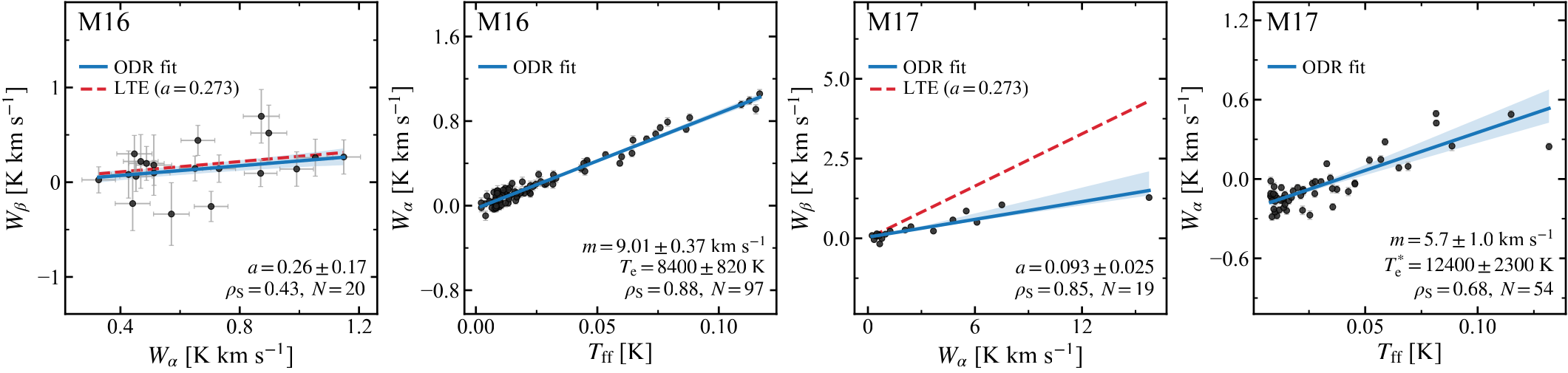}
    \caption[Linear regressions for M16 and M17]{Linear regressions for M16 (left pair) and M17 (right pair). Each pair shows H$n\beta$ versus H$n\alpha$ integrated brightness, followed by H$n\alpha$ versus $T_{\rm ff}$, the free--free brightness temperature extrapolated from the Effelsberg map to 29.65\,GHz. Blue lines show the ODR fits, with central 68 per cent bootstrap bands. Red dashed lines show the optically thin LTE ratio of 0.273 for equally weighted transitions. Annotations give the fitted slopes, the Effelsberg-based temperatures, the Spearman coefficients $\rho_{\rm S}$, and the numbers of fitted pixels $N$. The M17 temperature is an LTE-equivalent estimate.}
    \label{fig:rrl-diagnostics}
\end{figure*}

Under optically thin LTE conditions, the relative strengths of hydrogen RRLs depend mainly on their oscillator strengths, tabulated for high-lying hydrogen transitions by \citet{menzel1969}. We calculated the oscillator strengths for the COMAP transitions following \citet{Morabito2014} and used them to predict the integrated line brightnesses at $T_{\rm e}=8000$\,K. The ratio of the mean brightnesses of the seven H$n\beta$ and five H$n\alpha$ transitions is $W_\beta/W_\alpha=0.273$ for equal weights within each family. Using only the transitions retained in each of the three M17 pointings, we obtained ratios of 0.252--0.278. The stacked cubes do not record individual transition weights at each pixel, so we used the equal-weight ratio as the reference in Fig.~\ref{fig:rrl-diagnostics}.

We fitted a linear relation between the integrated line brightnesses using orthogonal distance regression (ODR),
\begin{equation}
    W_\beta = a_{\beta/\alpha}W_\alpha+c,
    \label{eq:rrl-tt}
\end{equation}
where $W_\alpha$ and $W_\beta$ are the velocity-integrated brightness temperatures in K\,km\,s$^{-1}$, $a_{\beta/\alpha}$ is the fitted line ratio, and $c$ is the relative zero-level offset between the maps. For this regression, we averaged the native-resolution maps into 5\,arcmin pixels, requiring at least 80 per cent coverage in each line. Within each aperture we selected pixels with H$n\alpha$ signal-to-noise ratios of at least five and $\sigma_{W_\alpha}<2$\,K\,km\,s$^{-1}$. The selection imposed no cut on H$n\beta$ brightness. To estimate the slope uncertainties, we resampled the pixel pairs with replacement and multiplied the bootstrap deviations by 1.2 as an approximate correction for spatial correlations. Figure~\ref{fig:rrl-diagnostics} shows the line-ratio fits for both regions. For M16, we obtained $a_{\beta/\alpha}=0.26\pm0.17$, consistent with the LTE prediction but too uncertain to rule out substantial departures from it. In M17, the fitted slope of $0.093\pm0.025$ is about one-third of the optically thin LTE prediction. At 5\,GHz, \citet{Davies1971} also found a lower H138$\beta$/H110$\alpha$ ratio in M17 than expected in LTE, while M16 was consistent with LTE.

The brightest H$n\alpha$ pixel in M17 lies well apart from the others in Fig.~\ref{fig:rrl-diagnostics}. Excluding it increased the slope to 0.125, still well below the LTE prediction. Varying the H$n\alpha$ signal-to-noise threshold from three to seven gave slopes of 0.092--0.093. For each of the 19 fitted pixels, we compared the scatter in the 20 off-line channels with the predicted noise. The median ratio was 1.50 for H$n\alpha$ and 2.25 for H$n\beta$. Rescaling the uncertainties by these factors or subtracting the off-line mean in each pixel left the slope at 0.093. In the M17 pointings, PCA filtering may have attenuated H$n\beta$ relative to H$n\alpha$. The white-noise simulations set the threshold for removing a mode but did not measure the signal loss. The stacked spectra alone cannot distinguish differential filtering from an intrinsic departure from LTE.

To estimate the electron temperature, we compared the integrated H$n\alpha$ brightness separately with the Effelsberg 2.695\,GHz, Parkes 4.85\,GHz, and Nobeyama 10\,GHz continuum maps. Assuming that optically thin free--free emission accounts for the nebular continuum at these frequencies, we extrapolated each continuum map to the effective H$n\alpha$ frequency, $\nu_{\rm eff}=29.65$\,GHz, using $T_{\rm b}\propto\nu^{-2.12}$. The line and continuum maps were matched to a resolution of 6\,arcmin and sampled on the same 5\,arcmin grid. For each region, the three fits used a common set of valid pixels within the source aperture. We imposed no lower H$n\alpha$ signal-to-noise threshold for these fits. The M17 temperature diagnostic includes only pixels with $W_\alpha\leq0.5$\,K\,km\,s$^{-1}$, so it does not sample the brightest line-emitting core. For each continuum map, we fitted
\begin{equation}
    W_\alpha=m_\alpha T_{\rm ff}+c_\alpha,
    \label{eq:rrl-line-continuum}
\end{equation}
where $T_{\rm ff}$ is the extrapolated continuum brightness temperature in K, $m_\alpha$ is the line-to-continuum slope in km\,s$^{-1}$, and $c_\alpha$ is an additive offset in K\,km\,s$^{-1}$. The corresponding LTE electron temperature is
\begin{equation}
    \frac{T_{\rm e}^{*}}{\mathrm{K}}=
    \left[
        7561.2
        \left(\frac{\nu_{\rm eff}}{\mathrm{GHz}}\right)^{1.1}
        \left(\frac{m_\alpha}{\mathrm{km\,s^{-1}}}\right)^{-1}
        (1+y^+)^{-1}
    \right]^{0.87},
    \label{eq:rrl-electron-temperature}
\end{equation}
where $y^+=n(\mathrm{He}^+)/n(\mathrm{H}^+)$ is the ionized helium-to-hydrogen abundance ratio \citep{Quireza2006}. The numerical coefficient follows from expressing the usual peak-temperature and linewidth relation in terms of integrated brightness, using the Gaussian area factor $\sqrt{\pi/(4\ln2)}$. We adopted $y^+=0.078\pm0.004$ for M16 and a fixed value of 0.080 for the LTE-equivalent diagnostic in M17.

Figure~\ref{fig:rrl-diagnostics} shows the fits to the Effelsberg data. M16 follows a tighter line-to-continuum relation than M17, whose larger scatter limits the precision of the temperature estimate despite its brighter line emission. For each nebula, we took the arithmetic mean of the three temperature estimates. All three fits use the same H$n\alpha$ map and cover the same area, so their temperature estimates are correlated. Our joint spatial block bootstrap accounted for this covariance by resampling the same 10\,arcmin sky blocks in all three fits. We also propagated a shared 3 per cent RRL calibration uncertainty, independent 10 per cent calibration uncertainties for the continuum surveys, and the adopted helium-abundance uncertainty for M16. Increasing the block size to 15\,arcmin changed the resulting uncertainties by less than 10 per cent.

The combined estimates are $T_{\rm e}=8360\pm550$\,K for M16 and $T_{\rm e}^{*}=12600\pm1200$\,K for M17, where the quoted uncertainties are the standard deviations of the combined realizations. Table~\ref{tab:electron-temperatures} compares these results with previous measurements. Our M16 temperature lies within the range of published RRL estimates, although differences in angular resolution and spatial coverage prevent a direct comparison with individual positions. We adopted this temperature for the free--free modelling throughout this work. In M17, the uncertainty in the relative recovery of H$n\alpha$ and H$n\beta$ limits our test of LTE. We therefore quote $T_{\rm e}^{*}$ as an LTE-equivalent temperature. Its higher value alone is insufficient evidence for hotter gas. For the free--free modelling of M17, we adopted $T_{\rm e}=8000$\,K \citep{Paladini2003,Davies1971}.

\begin{table}
\centering
\caption{Electron-temperature measurements towards M16 and M17. Our values combine the three line-to-continuum regressions described in Section~\ref{sec:rrl-lte}.}
\label{tab:electron-temperatures}
\footnotesize
\setlength{\tabcolsep}{2pt}
\renewcommand{\arraystretch}{1.25}

\begin{tabular*}{\columnwidth}{
    @{\extracolsep{\fill}}
    lccc
    r@{\extracolsep{0pt}\,}l
    @{\extracolsep{\fill}}c@{}
}
\toprule
\toprule
Region
& \begin{tabular}[c]{@{}c@{}}
    $(\ell,b)$ \\ {[deg]}
  \end{tabular}
& Transition
& \begin{tabular}[c]{@{}c@{}}
    $\theta_{\rm beam}$ \\ {[arcmin]}
  \end{tabular}
& \multicolumn{2}{c}{
    \begin{tabular}[c]{@{}c@{}}
        $T_{\rm e}$ \\ {[K]}
    \end{tabular}}
& Ref. \\
\midrule

M16
& --
& H$n\alpha$
& 6.0
& $8360$ & $\mathord{\pm}550$
& \textit{This work} \\

\addlinespace[0.3em]

M16S
& $(16.936,+0.760)$
& H91/92$\alpha$
& 3.2
& $7740$ & $\mathord{\pm}120$
& (1) \\

M16N
& $(16.984,+0.930)$
& H91/92$\alpha$
& 3.2
& $6890$ & $\mathord{\pm}60$
& (1) \\

M16N
& $(16.995,+0.860)$
& H91/92$\alpha$
& 3.2
& $6970$ & $\mathord{\pm}70$
& (1) \\

M16S
& $(16.978,+0.808)$
& H85$\alpha$
& 2.7
& $8700$ & $\mathord{\pm}1000$
& (2) \\

M16N
& $(17.010,+0.863)$
& H85$\alpha$
& 2.7
& $7800$ & $\mathord{\pm}900$
& (2) \\

M16S
& $(16.920,+0.750)$
& H110$\alpha$
& 6.5
& $7500$ & $\mathord{\pm}1000$
& (3) \\

\midrule

M17$^\dagger$
& --
& H$n\alpha$
& 6.0
& $12600$ & $\mathord{\pm}1200$
& \textit{This work} \\

\addlinespace[0.3em]

M17
& $(15.035,-0.680)$
& H91/92$\alpha$
& 3.2
& $5720$ & $\mathord{\pm}60$
& (1) \\

M17
& $(15.095,-0.710)$
& H91/92$\alpha$
& 3.2
& $9280$ & $\mathord{\pm}120$
& (1) \\

M17
& $(15.040,-0.690)$
& H110$\alpha$
& 6.5
& $8000$ & $\mathord{\pm}800$
& (3) \\

\bottomrule
\end{tabular*}

\smallskip
\begin{minipage}{\columnwidth}
\footnotesize
\textbf{References:} (1) \citet{Quireza2006}. (2) \citet{Higgs1979}. (3) \citet{Davies1971}.
\textbf{Notes:} H91/92$\alpha$ denotes H91$\alpha$ and H92$\alpha$. $^\dagger$LTE-equivalent estimate, not adopted for the free--free modelling.
\end{minipage}
\end{table}

\section{Ionizing-photon budget and equivalent stellar content}
\label{sec:lyman}

The fitted free--free emission gives the hydrogen ionization rate within each aperture, $Q_{\rm radio}$. Stellar censuses provide an independent estimate of $Q_\star$, the rate at which the stars emit Lyman-continuum photons with energies above 13.6\,eV. Comparing the two rates tells us how much of the stellar photon budget is needed to sustain the observed ionization in M16 and M17.

Reconciling the ionization inferred from nebular emission with the known stellar population has been a longstanding observational problem. Early radio surveys identified nebulae without known nearby OB stars \citep{Terzian1970}. In S269, \citet{Matsakis1976} found that the identified B6 star could not explain the radio emission and discussed a hotter, obscured candidate as the ionizing source. Similar difficulties arose in NGC~2024, where infrared studies showed that the proposed exciting sources could not account for the nebular ionization \citep{Thompson1981,BlackWillner1984}. \citet{Bik2003} subsequently identified IRS~2b as a star capable of sustaining the observed ionization. In RCW~49, \citet{Rauw2007} found that the identified massive stars supplied substantially fewer ionizing photons than required by the radio emission.

For optically thin free--free emission in ionization equilibrium, we calculated $Q_{\rm radio}$ using the calibration of \citet{Murphy2011},
\begin{equation}
\begin{split}
    Q_{\rm radio} ={}&
    7.54\times10^{46}
    \left(\frac{T_{\rm e}}{10^4\,{\rm K}}\right)^{-0.45}
    \left(\frac{\nu}{\rm GHz}\right)^{0.1} \\
    &{}\times
    \left(\frac{S_{\nu,\rm ff}}{\rm Jy}\right)
    \left(\frac{D}{\rm kpc}\right)^2
    \,{\rm s^{-1}},
\end{split}
\label{eq:lyman-continuum}
\end{equation}
where $T_{\rm e}$ is the electron temperature, $\nu$ is the observing frequency, $S_{\nu,\rm ff}$ is the free--free flux density, and $D$ is the distance. We evaluated the fitted free--free component at 30\,GHz for each SED posterior sample within the apertures in Table~\ref{tab:apertures}. The spinning-dust and thermal-dust contributions are separated in the SED fit and do not enter this calculation. Using the joint posterior preserves the uncertainty associated with this component separation. We adopted distances of $1.706\pm0.007$\,kpc for M16 \citep{Stoop2023} and $1.674^{+0.019}_{-0.018}$\,kpc for M17 \citep{Stoop2024}. The electron temperatures were held fixed at the values used in the SED analysis, 8360\,K and 8000\,K, respectively. The quoted uncertainties include the SED posterior and distance contributions. We applied no additional helium correction. $Q_{\rm radio}$ counts ionizations of gas within the aperture. Photons absorbed by dust or escaping the region increase the required stellar output without contributing to this rate.

\begin{table}
\centering
\caption{Stellar and nebular ionizing-photon rates for M16 and M17, in units of $10^{49}\,{\rm s^{-1}}$. Literature radio estimates are rescaled to distances of 1.706 and 1.674\,kpc, respectively. Stellar estimates retain their published values.}
\label{tab:ionising-budget}
\footnotesize
\setlength{\tabcolsep}{2pt}
\renewcommand{\arraystretch}{1.25}

\begin{tabular*}{\columnwidth}{@{\extracolsep{\fill}}ccccc@{}}
\toprule
\toprule
\multicolumn{2}{c}{M16}
& \multicolumn{2}{c}{M17}
& \\
\cmidrule(lr){1-2}
\cmidrule(lr){3-4}
$Q_\star$ & $Q_{\rm radio}$
& $Q_\star$ & $Q_{\rm radio}$
& Ref. \\
\midrule

-- & $3.51^{+0.15}_{-0.16}$
& -- & $16.9\pm0.6$
& \textit{This work} \\

-- & --
& $(13.5\pm6.8)^{\rm a}$ & $\simeq16$
& (1) \\

-- & --
& $\simeq30$ & $(21.5\,/\,18.6)^{\rm b}$
& (2) \\

$\simeq7.4$ & --
& -- & --
& (3) \\

$4.3\pm2.9$ & $1.7\pm0.4$
& $22.4\pm4.1$ & $7.0\pm0.6$
& (4) \\

-- & --
& -- & $\simeq15$
& (5) \\

$(8.4\,/\,6.3)^{\rm c}$ & --
& -- & --
& (6) \\

\bottomrule
\end{tabular*}

\smallskip
\begin{minipage}{\columnwidth}
\footnotesize
\textbf{References:} (1) \citet{Pellegrini2007}. (2) \citet{ChomiukPovich2011}. (3) \citet{McLeod2016}. (4) \citet{Binder2018}. (5) \citet{Zhu2023}. (6) \citet{Karim2025}.

\textbf{Notes:} Literature uncertainties are scaled with the corresponding rates. The radio estimates of \citet{Binder2018} are also adjusted to our adopted electron temperatures. $^{\rm a}$Approximate 50 per cent uncertainty. $^{\rm b}$From 5 and 15\,GHz, respectively. $^{\rm c}$Alternative stellar estimates for the same cluster.
\end{minipage}
\end{table}

Table~\ref{tab:ionising-budget} compares our measurements with published stellar and nebular estimates. To place the radio measurements on a common distance scale, we multiplied the literature rates and their quoted uncertainties by $(D_{\rm adopted}/D_{\rm pub})^2$. For \citet{Binder2018}, we also converted from $T_{\rm e}=10^4$\,K to our adopted temperatures using the $T_{\rm e}^{-0.5}$ dependence in their equation~(8). Other published temperature assumptions were retained. These include $T_{\rm e}=7000$\,K in the M17 analysis of \citet{Zhu2023}, whose H41$\alpha$-to-continuum conversion includes temperature-dependent departure coefficients. The stellar estimates retain their published values because rates inferred from spectral classifications do not follow a simple distance-squared scaling. Published radio uncertainty budgets were scaled with the corresponding rates, without adding uncertainties in our adopted distances or temperatures.

The fitted free--free flux densities imply $Q_{\rm radio}=(3.51^{+0.15}_{-0.16})\times10^{49}\,{\rm s^{-1}}$ for M16 and $(16.9\pm0.6)\times10^{49}\,{\rm s^{-1}}$ for M17. The factor of approximately five between the regions reflects the brighter free--free emission of M17 at a similar distance. For reference, the observational calibration of \citet{Martins2005} gives $Q_{\rm O7V}=10^{48.75}\,{\rm s^{-1}}$ for an O7\,V star. Our measurements correspond to equivalent populations of $6.2\pm0.3$ and $30.0\pm1.1$ O7\,V stars. These numbers express the ionizing luminosity on a common stellar scale and are not estimates of the actual number of OB stars. The real populations span a range of spectral types, with the earliest O stars contributing disproportionately to the ionizing output.

For M16, our radio-derived rate is 42--56 per cent of the stellar rates calculated by \citet{Karim2025} from the alternative \citet{Stoop2023} and \citet{Hillenbrand1993} censuses. The estimate of \citet{McLeod2016}, based on the O-star census of \citet{Evans2005}, gives a similar comparison. These estimates indicate that NGC~6611 can supply the ionization measured within our aperture, with additional photons available for absorption by dust or ionization of surrounding gas. The lower stellar estimate of \citet{Binder2018}, $Q_\star=(4.3\pm2.9)\times10^{49}\,{\rm s^{-1}}$, overlaps our radio measurement. The published censuses support a sufficient stellar ionizing output, although they give different estimates of the remaining photon budget.

For M17, our radio measurement lies below the central stellar estimates of \citet{Binder2018} and \citet{ChomiukPovich2011}. It overlaps the $Q_\star=(13.5\pm6.8)\times10^{49}\,{\rm s^{-1}}$ estimate of \citet{Pellegrini2007}, which includes an estimated contribution from unidentified stars. Their spread illustrates the influence of stellar classifications, unresolved multiple systems, and atmosphere calibrations on the inferred photon budget.

Differences between the radio estimates remain after conversion to a common distance. For M17, our result is close to the value inferred from the \citet{Felli1984} measurement quoted by \citet{Pellegrini2007} and to the H41$\alpha$ estimate of \citet{Zhu2023}. The 5 and 15\,GHz estimates reported by \citet{ChomiukPovich2011} are higher. Our measurements exceed the distance- and temperature-corrected values of \citet{Binder2018} by factors of approximately two for M16 and 2.4 for M17. Aperture coverage, background subtraction, and the treatment of the thermal continuum can contribute to these differences. Our estimates refer to the emission retained within the photometric apertures after subtraction of the local background.

The published stellar populations can account for the ionization traced by our aperture measurements in both regions. Their central estimates generally leave room for dust absorption and ionization beyond the measured apertures, processes that also affect the photon budgets of other massive star-forming regions \citep{Binder2018}. Quantifying those contributions requires a stellar census matched to the observed gas and an independent constraint on dust absorption.

\section{Conclusions}
\label{sec:conclusions}

We have used COMAP 26--34\,GHz continuum and radio recombination-line observations, together with radio-to-infrared ancillary data, to investigate the microwave emission in M16 and M17. The integrated SEDs and the analysis of the diffuse field connect the microwave excess to its infrared environment, while the RRLs and free--free emission constrain the ionized gas and its stellar ionizing requirements. Our main conclusions are as follows.

\begin{enumerate}

    \item Spinning dust contributes to the microwave emission of both nebulae despite their dominant free--free continua. The bootstrap favours spinning dust at $>3.62\sigma$ in M16 and $2.44\sigma$ in M17. The fitted component accounts for 28 per cent of the modelled 30\,GHz flux density in M16 and 16 per cent in M17. Detecting the excesses within the nebular apertures supports their association with the nebulae and their immediate surroundings. Although M17 is brighter at radio frequencies, its smaller fractional excess is harder to distinguish from the free--free continuum.

    \item M17 has approximately three times the spinning-dust brightness per unit dust optical depth of M16, with a similar contrast in the inferred radiation-field strength. The two regions have consistent emissivities after normalization by $\tau_{353}G_0$, and comparable microwave-to-8\,$\upmu$m ratios. This agreement supports a common small-grain population emitting under different local conditions. The fractional microwave excess alone is insufficient to compare the strength of spinning-dust emission between regions.

    \item Of the 19 dust templates, the stellar-continuum-corrected IRAC 8\,$\upmu$m map gives the best fit to the diffuse emission in all eight COMAP bands under both free--free prescriptions. The correction for stellar emission improves the fit in both cases. The microwave residuals after free--free and background subtraction follow infrared structures even in the bright regions excluded from the fits. The template fits associate the diffuse microwave emission around both nebulae with PAH-bright cloud surfaces. PAHs are plausible spinning-dust carriers, although the spatial association does not distinguish them from other very small grains in the same environment.

    \item In M16, the measured line ratio is compatible with LTE, and the combined line-to-continuum estimate gives $T_{\rm e}=8360\pm550$\,K after accounting for correlated uncertainties. In M17, the line ratio is inconsistent with a single optically thin LTE description. The higher LTE-equivalent temperature need not imply hotter gas. For the free--free analysis of M17, we adopted $T_{\rm e}=8000$\,K.

    \item The known stellar populations can supply the ionizing photons required by the free--free emission in both apertures. Differences among the radio measurements persist after distance rescaling and may reflect the choice of aperture, background subtraction and continuum separation.

\end{enumerate}

COMAP samples the microwave spectrum around 30\,GHz at sufficient angular resolution to distinguish the bright nebulae from the surrounding diffuse emission. Combined with ancillary data, these observations reveal a dust-correlated component beneath the dominant free--free continuum and connect it to PAH-bright material. The RRLs measured within the same band test the LTE assumption and constrain the electron temperature.

\section*{Acknowledgements}

GAH acknowledges support from the Dean's Doctoral Scholarship at the University of Manchester. CD and SEH acknowledge funding from the STFC (Consolidated Grant ST/P000649/1) and UKSA (LiteBIRD UK ST/Y005945/1). KAC is supported by the US National Science Foundation (NSF) under Award Nos. 2206834 and 2406627. TP acknowledges support from NSF AST-1518282. PCB was supported by the US Department of Energy under Grant DE-SC0025879. JG acknowledges support from the Keck Institute for Space Science, NSF AST-1517108 and the University of Miami and Hugh Medrano for assistance with cryostat design. JL acknowledges support from the Research Council of Norway through grant 357701. SRM acknowledges the support of the DoD SMART Fellowship Program. This work was carried out in part at the Jet Propulsion Laboratory, California Institute of Technology, under a contract with the National Aeronautics and Space Administration (80NM0018D0004). This material is based upon work supported by the NSF under
Award No.\ 2206834. This work made use of \texttt{NumPy} \citep{Harris2020}, \texttt{SciPy} \citep{Virtanen2020}, \texttt{Matplotlib} \citep{Hunter2007}, \texttt{Astropy} \citep{Astropy2013,Astropy2018,Astropy2022}, and \texttt{pandas} \citep{McKinney2010}. Aperture photometry and map reprojection used \texttt{Photutils} \citep{Bradley2025} and \texttt{reproject} \citep{Robitaille2020}, respectively. HEALPix maps were handled with \texttt{healpy} \citep{Gorski2005,Zonca2019}. Posterior sampling and visualization used \texttt{emcee} \citep{Foreman-Mackey2013} and \texttt{corner} \citep{Foreman-Mackey2016}. GAH used ChatGPT and Codex (OpenAI) to assist with the revision of the manuscript, literature searches, the development of code, and the preparation of figures. Claude (Anthropic) was used exclusively for coding assistance. Multiple model versions were used throughout this work, and a complete record of the versions used is unavailable. GAH directed and reviewed the AI-assisted work. The authors conceived the study, made all scientific decisions, interpreted the results, and take full responsibility for the scientific content of this paper.

\section*{Data Availability}

The COMAP 26.5, 27.5, 28.5, 29.5, 30.5, 31.5, 32.5 and 33.5\,GHz maps of the Galactic plane used in this analysis can be made available upon request to the authors. We also plan to release the full COMAP Galactic plane survey data, described in \cite{Rennie2022}, to the community in a future publication.

\bibliographystyle{mnras}
\bibliography{refs,planck_MNRAS,refs_M16_M17,extra_refs}

% \appendix
% \section{RRL reduction details}\label{app:rrl-reduction}
%
% We excluded persistently flagged feeds. High system temperatures or strong time-correlated noise typically led us to reject 15--20 per cent of scans. Before filtering, we flagged channels where a 400-channel running median reduced the rms by more than 5 per cent. We discarded the scan if a flagged channel lay on either edge of the line mask.
%
% To preserve extended emission, we omitted the high-pass filter used by \citet{Lunde2024} during normalization. Before computing the frequency covariance matrix, we subtracted each channel's time average and normalized by its white-noise rms, estimated from the rms of successive time differences divided by $\sqrt{2}$.
%
% At each time sample, the baseline fit extended 100 channels on either side of the rest frequency. We masked the nearest 15 on each side (25 for H$n\alpha$ in the M17 pointings). Successive $\chi^2$ difference tests set the polynomial order at 20 per cent significance ($\Delta\chi^2=1.642$ for one additional degree of freedom). After subtraction, we kept the central 50 channels (about $\pm500$\,km\,s$^{-1}$). We rejected segments with residual curvature in the time-averaged spectrum and transition maps with poor line recovery or substantial spectral residuals.
%
% For display only, we subtracted the inverse-variance-weighted mean over $240\leq|V_{\rm LSR}|\leq440$\,km\,s$^{-1}$ from each profile and added its uncertainty in quadrature to the channel errors.

\bsp
\label{lastpage}

\end{document}